\documentclass[11pt,aps,prd,onecolumn,nofootinbib,amsmath,amssymb,
  superscriptaddress,floatfix]{revtex4-2}

\usepackage{graphicx}
\usepackage{dcolumn}
\usepackage{bm}
\usepackage{xcolor}
\usepackage{cancel}
\usepackage[colorlinks=true,citecolor=blue,linkcolor=blue,anchorcolor=blue,filecolor=blue,
urlcolor=blue]{hyperref}
\usepackage{soul}
\usepackage{slashed}

\newcommand{\ee}{\mathrm{e}}
\newcommand{\dd}{\mathrm{d}}
\newcommand{\ii}{\mathrm{i}}

\newcommand{\Msun}{M_\odot}
\newcommand{\loc}{{\rm loc}}
\newcommand{\flt}{{\rm flat}}
\newcommand{\Rc}{\mathcal R}

\begin{document}

\title{Does gravity modify the equation of state inside neutron stars? \\ A local-observer calculation for Dirac fermions}

\author{Luis F. Benique}
\affiliation{Instituto de F\'\i sica, Universidade Federal do Rio de Janeiro,
Caixa Postal 68528, 21941-972, Rio de Janeiro, RJ, Brazil}
\affiliation{Escuela Profesional de F\'isica, Universidad Nacional de San Agust\'in, \\Av.\ Independencia S/N, Arequipa 04000, Per\'u}

\author{Jos\'e C. Jim\'enez}
\affiliation{Department of Astrophysics, The Brazilian Center for Research in Physics (CBPF), Rua Dr. Xavier Sigaud, 150, URCA, Rio de Janeiro CEP 22210-180, RJ, Brazil}
\affiliation{Universidad Tecnol\'ogica del Per\'u, Arequipa, Per\'u}

\date{\today}

\begin{abstract}
The equation of state of neutron-star matter is almost always computed in flat space and then inserted into the general-relativistic structure equations. We test this practice by quantizing Dirac fermions on a static, spherically symmetric star in Painlev\'e--Gullstrand coordinates, in which space is flat and gravity enters through a lapse and a shift function fixed by the metric. The Dirac Hamiltonian acquires a Hermitian term proportional to the shift, and in the local-density approximation the single-particle energy depends on the angle between the momentum and the radial direction. We show that the grand partition function is exactly the flat-space one once the temperature and the chemical potentials are replaced by their Tolman--Klein redshifted values, for any mass, temperature and composition. The whole dependence on the shift is a Lorentz boost between the freely falling frame and the static fluid, so the pressure in local variables is the flat one, and the result does not depend on the slicing or on the tetrad because the partition function involves only the Killing generator of time translations. For degenerate neutron matter, $npe$ matter in $\beta$ equilibrium, polytropes, the MIT bag model and the Walecka model, the Tolman--Oppenheimer--Volkoff and radial-pulsation problems are therefore the standard ones. We also show how spurious effects linear in the shift arise when the radial momentum is replaced by its modulus or when the lapse is set to one inside matter. Our calculation puts the equivalence-principle argument of Harrison, Thorne, Wakano and Wheeler and the general proof of Li \emph{et al.} on an explicit field-theoretic footing.
\end{abstract}

\maketitle

\section{Introduction}
Gravitational-wave detectors such as the LIGO--Virgo--KAGRA network~\cite{LVK}, and in the coming decade the Einstein Telescope~\cite{ET}, are turning neutron-star (NS) mergers into laboratories for dense matter. The gravitational and electromagnetic signals, together with the neutrino bursts, carry information about matter that is hot, dense and far from equilibrium.

Describing such an event requires general-relativistic hydrodynamics with dissipation, formulated in a way that respects causality in the non-linear regime (see, e.g., Ref.~\cite{BDN}). Whatever the formulation, the equations have to be closed with an equation of state (EoS) that relates pressure, energy density and entropy density to the baryon density, composition and the temperature.

Ideally, quantum chromodynamics (QCD), i.e. the fundamental theory of strong interactions would provide this input, but the fermionic sign problem prevents lattice simulations at finite baryon density~\cite{Nagata}, and one has to rely on effective models of hadronic and quark matter constrained by heavy-ion collisions and by astrophysical observations~\cite{Sorensen}.

All of these models share one assumption: spacetime curvature is ignored when the EoS is computed. This is true for cold, $\beta$-equilibrated NSs as much as for protoneutron stars and mergers. For the violent cases a proof would require fully dynamical simulations which is beyond current scope\footnote{It is expected that the main conclusion of the present work also applies to those numerical-relativity situations.}. Cold NSs, however, are quasistatic (static, spherically symmetric, with all reactions equilibrated), and for them the question can be addressed analytically.

The classic answer goes back to Harrison, Thorne, Wakano and Wheeler (HTWW)~\cite{HTWW}, who argued qualitatively, and independently of the microphysics, that curvature plays no role in the statistical mechanics of the stellar interior. The same assumption underlies the work of Oppenheimer and Volkoff~\cite{OV}, who integrated the Tolman--Oppenheimer--Volkoff (TOV) equations for a degenerate neutron gas and found a maximum mass near $0.7\,\Msun$. The argument compares ranges: the strong and weak interactions are short ranged, the electromagnetic interaction is tamed by charge neutrality, and gravity only shapes the star as a whole (see also Refs.~\cite{Glendenning,Weber}). One may therefore compute partition functions in imaginary-time Minkowski space $\mathbb R^3\times S^1_\beta$.

Attempts to go beyond this qualitative statement have reached different conclusions. Hossain and Mandal~\cite{HM1,HM2} studied the effect of the temporal metric function on the Dirac equation for a degenerate neutron gas and on the Walecka model and reported sizeable modifications. More recently Mandal~\cite{Mandal2025} formulated thermal field theory in Riemann normal coordinates (RNC) and computed curvature corrections to thermodynamic quantities. On the other side, Li \emph{et al.}~\cite{Li} gave a general thermodynamic argument showing that the EoS cannot depend explicitly on position or on the metric functions.

In this paper we carry out the microscopic calculation for Dirac fermions keeping the metric functions exactly, and we locate the steps where spurious gravitational effects can creep in. Section~\ref{sec:approaches} reviews the existing arguments, including the RNC expansion of Ref.~\cite{Mandal2025}, which we extend to massive fermions in Appendix~\ref{app:curv}. Section~\ref{sec:dirac} derives the Dirac equation in the Painlev\'e--Gullstrand (PG) tetrad, with lapse and shift, and the corresponding Hamiltonian. Section~\ref{sec:thermal} computes the partition function, shows that it reduces to the flat-space one in local variables, discusses the local-density approximation and explains why the result cannot depend on the frame. Section~\ref{sec:limits} covers the standard compact-star models, Sec.~\ref{sec:walecka} the Walecka model for $npe$ matter in $\beta$ equilibrium, and Sec.~\ref{sec:stars} the consequences for the structure and stability equations, including a numerical test with the metric functions of actual stellar models and the origin of the modifications reported in Refs.~\cite{HM1,HM2}. We use $\hbar=c=k_B=1$ and the signature $(+,-,-,-)$.

\section{Overview of Approaches to test a decoupling of matter from gravity}\label{sec:approaches}

\subsection{Qualitative Estimates of HTWW, Glendenning and Weber} 

The range argument of HTWW can be made semi-quantitative with one line. Gravity can affect a microscopic calculation only through the variation of the metric across the relevant quantum length, which for a degenerate gas is the de Broglie wavelength $\lambda_{\rm dB}=1/p_F$, with $p_F$ the Fermi momentum. For a free Fermi gas $p_F=(3\pi^2n)^{1/3}$, where $n$ is the number density of one species. Taking neutron matter at twice the nuclear saturation density, $n_B=2n_0$ with $n_0=0.16$~fm$^{-3}$~\cite{Glendenning}, gives $p_F\simeq420$~MeV and $\lambda_{\rm dB}\simeq0.47$~fm. The metric varies over the stellar radius, $L\sim R\simeq10$--$14$~km~\cite{LattimerPrakash}, i.e.\ $L\simeq10^{19}$~fm, so that $\lambda_{\rm dB}/L\simeq5\times10^{-20}$. Notice that the metric functions themselves are not small at all. With $G$ the gravitational constant and $M$ the stellar mass, the compactness $2GM/R$ is $0.34$ for a canonical $1.4\,\Msun$ star of radius $12$~km and exceeds $0.5$ for the most massive configurations~\cite{LattimerPrakash}. The equivalence principle asserts that the \emph{values} of the metric functions can be removed by a suitable local frame and only their \emph{gradients} carry physics. Making this precise for a many-body system, which is neither a point nor at rest in an arbitrary frame, is what the rest of the present work is about.

\subsection{Generic Proof} 

Li \emph{et al.}~\cite{Li} considered a relativistic ideal fluid with conserved charges and chemical potentials $\{\mu_i\}$ and allowed the pressure $P$ to depend on position, $P=P(T,\{\mu_i\};r)$, with $T$ the temperature and $r$ the radial coordinate. Local thermodynamic equilibrium means
\begin{equation}
\varepsilon=Ts+\sum_i\mu_in_i-P,\qquad s=\frac{\partial P}{\partial T},\quad n_i=\frac{\partial P}{\partial\mu_i},
\label{eq:thermo}
\end{equation}
where $\varepsilon$, $s$ and $n_i$ are the energy density, the entropy density and the number densities. Combining the conservation of the energy--momentum tensor $T^{\mu\nu}$, $\nabla_\mu T^{\mu\nu}=0$, with Eq.~\eqref{eq:thermo} they showed that $\partial P/\partial r=0$ at fixed $T$ and $\mu_i$, i.e.\ $P=P(T,\{\mu_i\})$. Gravity enters only through the redshift of temperature and chemical potentials, the Tolman~\cite{Tolman,TolmanEhrenfest} and Klein~\cite{Klein} laws, and since spacetime is asymptotically flat the function $P(T,\{\mu_i\})$ can be read off at infinity, in flat space. The argument is purely thermodynamic, which is both its strength and its limitation. It does not tell us which step of a field-theoretic calculation would go wrong if one found otherwise. Sections~\ref{sec:dirac}--\ref{sec:thermal} fill that gap.

\subsection{Explicit Dependence on the Metric Functions} 

Hossain and Mandal~\cite{HM1,HM2} assumed an explicit dependence on the temporal metric function $\nu(r)$ defined in Eq.~\eqref{eq:schw} below, $P=P(T,\{\mu_i\};\nu)$. With the same ingredients Li \emph{et al.}\ showed that $\partial P/\partial\nu=0$ at fixed $T,\mu_i$ (which our calculations below also reproduce). The dependence on the metric functions that one finds at first sight in the partition function sits entirely in a volume Jacobian and in the redshift of $T$ and $\mu$, as it can be seen in Eq.~\eqref{eq:main} below. The step at which the explicit dependence of Refs.~\cite{HM1,HM2} arises is identified in Sec.~\ref{sec:stars}, where its effect on the mass--radius relation is also quantified.

\subsection{Curvature Expansion in Riemann Normal Coordinates} 

Mandal~\cite{Mandal2025} took a different route. Thermal field theory is set up in RNC around a point, where the metric is $g_{\mu\nu}=\eta_{\mu\nu}-\tfrac13R_{\mu\alpha\nu\beta}x^\alpha x^\beta+\dots$ in terms of the Minkowski metric $\eta_{\mu\nu}$ and the Riemann tensor $R_{\mu\alpha\nu\beta}$, and the momentum-space propagator is expanded in powers of the curvature following Bunch and Parker~\cite{BunchParker}. For a scalar field of mass $m$ with a coupling $\xi\Rc\phi^2$ to the Ricci scalar $\Rc$, the leading term reads $G(k)=G_0-(\xi-\tfrac16)\Rc\,G_0^2+O(\Rc^2)$ with $G_0=(k^2+m^2)^{-1}$ and $k$ the Euclidean four-momentum. For Dirac fermions the squared operator $(\ii\gamma^\mu\nabla_\mu)^2=-\Box+\Rc/4$ fixes the effective coupling to $\xi_F=1/4$~\cite{Lichnerowicz,ParkerToms}. Mandal~\cite{Mandal2025} evaluated the pressure of a \emph{massless} degenerate Dirac gas to first order in $\Rc$, plus the $\Rc^2$ term proportional to $(\xi-\tfrac16)^2$, and concluded that curvature corrections should be kept for compact objects, without estimating their size.

Up to second order in the $\mathcal{R}^2$ expansion (see Appendix~\ref{app:curv}), curvature acts as a mass shift $\delta m^2=(\xi-\tfrac16)\Rc$, so that
\begin{equation}
P_1=\Big(\xi-\frac16\Big)\Rc\,\frac{\partial P_0}{\partial m^2},\qquad
P_2^{(\Rc^2)}=\frac12\Big(\xi-\frac16\Big)^2\Rc^2\frac{\partial^2P_0}{\partial(m^2)^2},
\label{eq:massshift}
\end{equation}
where $P_0$ is the flat-space pressure (now shown here) and $P_1$, $P_2^{(\Rc^2)}$ are the first- and second-order corrections, for any $m$, $T$ and $\mu$. The identity reproduces the scalar result of Ref.~\cite{Mandal2025}, $P=\pi^2T^4/90+\Rc T^2/144$ at $\xi=0$, and for Dirac fermions ($\xi_F=1/4$, two spin states) it gives
\begin{align}
P&=P_0-\frac{\Rc}{12}\Big[\frac{\mu^2}{4\pi^2}+\frac{T^2}{12}\Big]+\dots &&(m=0),\label{eq:P1massless}\\
P&=P_0-\frac{\Rc}{48\pi^2}\Big[k_F\omega_F-m^2\ln\frac{k_F+\omega_F}{m}\Big]+\frac{\Rc^2}{1152\pi^2}\ln\frac{k_F+\omega_F}{m}+\dots &&(T=0),\label{eq:P1massive}
\end{align}
where $k_F$ is the Fermi momentum and $\omega_F=\sqrt{k_F^2+m^2}$ the Fermi energy.

Three remarks put this approach in perspective. The first concerns size. Inside a NS the Ricci scalar is $\Rc=8\pi G(\varepsilon-3P)$. For $n_B=2n_0$ the energy density is dominated by the rest mass, $\varepsilon\simeq m_Nn_B\simeq300$~MeV\,fm$^{-3}$ with $m_N=939$~MeV the nucleon mass, and $P\ll\varepsilon$, which gives $\Rc\simeq1.0\times10^{-38}$~fm$^{-2}$ (a curvature radius of $10$~km). The relative correction is then $|P_1/P_0|=\Rc/(4\mu^2)\simeq10^{-40}$ at $\mu\simeq1$~GeV. Within this formalism curvature corrections are utterly negligible for any compact star. The second concerns completeness. The massless $\Rc^2$ term is infrared divergent, which tells us that the derivative expansion fails for modes with $k\lesssim\sqrt{\Rc}$. With a mass the divergence is regulated, as in Eq.~\eqref{eq:P1massive}, but the $m\to0$ limit is not uniform. 

The full $O(\Rc^2)$ term also contains $R_{\mu\nu}R^{\mu\nu}$, $R_{\mu\nu\rho\sigma}R^{\mu\nu\rho\sigma}$ and $\Box\Rc$~\cite{BunchParker,Vassilevich}, which are not of the mass-shift form, and some coefficients quoted in Ref.~\cite{Mandal2025} (the thermal $\Rc$ term appears there both as $-\Rc/144\beta^2$ and as $-\Rc/288\beta^2$, with $\beta=1/T$) are fixed unambiguously by Eq.~\eqref{eq:massshift}. The third remark is the important one and concerns scope. The RNC construction expands around a \emph{locally flat} point. By construction it sets the $O(1)$ metric factors (the $\ee^\nu$, $\ee^\lambda$ of Eq.~\eqref{eq:schw}, or the lapse and shift introduced in Sec.~\ref{sec:dirac}) to their Minkowski values and only asks about their second derivatives. 

It therefore cannot address the question that actually matters for the NS EoS, namely whether the $O(1)$ values of the metric functions change the local thermodynamics. That question is answered in Secs.~\ref{sec:dirac}--\ref{sec:thermal}, where the metric functions are kept exactly and only their gradients are expanded. Seen this way the two approaches are complementary. Ours settles the zeroth order (no effect) and the first order (it vanishes), while the RNC expansion is the natural language for the second order, where the corrections are of order $(\lambda_{\rm dB}/L)^2\simeq\Rc/p_F^2\simeq2\times10^{-39}$ for the numbers quoted above (see Table~\ref{tab:hierarchy}).

\begin{table}[t]
\small\begin{ruledtabular}
\begin{tabular}{lll}
Order & Content & Effect on the local pressure\\
\colrule
$\epsilon_g^0$ & values of $N,\Phi$ & none, exactly [Eq.~\eqref{eq:main}]\\
$\epsilon_g^1$ & $N',\Phi'$ & vanishes by symmetry (Sec.~\ref{sec:thermal})\\
$\epsilon_g^2$ & $N'',\Phi''$, $\Rc$, $R_{\mu\nu}$ & $\sim2\times10^{-39}$ (App.~\ref{app:curv})\\
\end{tabular}
\end{ruledtabular}
\caption{Hierarchy of gravitational effects on the local thermodynamics of a degenerate Fermi gas in a static star, ordered by the gradient-expansion parameter $\epsilon_g=\lambda_{\rm dB}/L$ defined in Eq.~\eqref{eq:epsg}. The lapse $N$ and the shift $\Phi$ are defined in Eqs.~\eqref{eq:PG} and \eqref{eq:Nv}, a prime denotes $\dd/\dd r$, and $\Rc$, $R_{\mu\nu}$ are the Ricci scalar and tensor. Numbers are for neutron matter at $n_B=2n_0$ ($p_F=420$~MeV, $\lambda_{\rm dB}=0.47$~fm, $\varepsilon=300$~MeV\,fm$^{-3}$) and $L=10$~km, for which $\epsilon_g^2=\Rc/p_F^2=2.2\times10^{-39}$.}
\label{tab:hierarchy}
\end{table}

\subsection{This work: An explicit local observer approach} 

One may still worry about what ``local" means in the thermodynamic proof. The equivalence principle says that an observer confined to a small neighborhood of a point cannot detect curvature, i.e.\ that physics is flat in Fermi or Riemann normal coordinates~\cite{ManasseMisner,PercheNeuser}. A many-body system, however, is not a point. A Fermi sea has a size, $\lambda_{\rm dB}$, and a preferred frame, the rest frame of the fluid. Rather than argue, we compute. We pick a concrete tetrad, keep the metric functions exactly, and follow the calculation through to the partition function, noting on the way which shortcuts would have produced a spurious gravitational modification of the EoS.

\section{Dirac equation in a Schwarzschild-like spacetime}\label{sec:dirac}

\subsection{Metric and Painlev\'e--Gullstrand Coordinates} 

A static, spherically symmetric star has the line element
\begin{equation}
\dd s^2=\ee^{\nu}\dd\bar t^{\,2}-\ee^{\lambda}\dd r^2-r^2\dd\Omega^2,\qquad \ee^{-\lambda}=1-\frac{2Gm(r)}{r},
\label{eq:schw}
\end{equation}
where $\bar t$ is the Schwarzschild time, $\dd\Omega^2=\dd\theta^2+\sin^2\theta\,\dd\varphi^2$, $\nu(r)$ and $\lambda(r)$ are the two metric functions, and $m(r)$ is the gravitational mass enclosed within $r$, with $m(R)=M$ at the surface. Following Painlev\'e and Gullstrand~\cite{Painleve,Gullstrand,MartelPoisson}, we introduce a new time coordinate through $\dd\bar t=\dd t-h(r)\dd r$ and fix $h$ by demanding that the coefficient of $\dd r^2$ become $-1$. Since $\ee^\nu\dd\bar t^{\,2}$ contributes $\ee^\nu h^2\dd r^2$, this requires $\ee^\nu h^2=\ee^\lambda-1$, i.e.\ $h=\ee^{-\nu/2}\sqrt{\ee^\lambda-1}$. The cross term is then $-2\ee^\nu h\,\dd t\,\dd r$, and the metric takes the form
\begin{equation}
\dd s^2=\ee^\nu\dd t^2-2\Phi\,\dd t\,\dd r-\dd r^2-r^2\dd\Omega^2,\quad
\Phi\equiv\sqrt{\ee^\nu(\ee^\lambda-1)} .
\label{eq:PG}
\end{equation}
The function $\Phi$ is the shift. In vacuum, where $\ee^\nu=\ee^{-\lambda}=1-2GM/r$, it reduces to $\Phi^2=2GM/r$. Our motivation for this slicing is not the horizon, which a NS does not have, but the fact that the surfaces $t=$const are \emph{flat}, $\dd l^2=\dd r^2+r^2\dd\Omega^2$, so that a flat-space momentum representation is available on each slice. Because $h$ depends on $r$ only, $t=\bar t+\int^rh\,\dd r'$ and the generator $\partial_t$ is the same Killing vector as $\partial_{\bar t}$. The shift vanishes at the center, where $m(r)\to0$ and $\ee^\lambda\to1$, and grows to $\Phi^2=2GM/R$ at the surface.

It is convenient to define the lapse $N$, a velocity $v$ and the associated boost factor $\gamma$~\cite{ADM},
\begin{equation}
N^2\equiv\ee^\nu+\Phi^2=\ee^{\nu+\lambda},\quad v\equiv\frac{\Phi}{N},\quad \gamma\equiv\frac1{\sqrt{1-v^2}}=N\ee^{-\nu/2}.
\label{eq:Nv}
\end{equation}
The name comes from the $3+1$ form of Eq.~\eqref{eq:PG}, $\dd s^2=N^2\dd t^2-(\dd r+\Phi\dd t)^2-r^2\dd\Omega^2$, and the meaning of $v$ and $\gamma$ will become clear once the tetrad is introduced. The Einstein equations for a static fluid give $\nu'+\lambda'=8\pi Gr\,\ee^\lambda(\varepsilon+P)>0$~\cite{Glendenning}, where a prime denotes $\dd/\dd r$, and $\nu+\lambda\to0$ at the surface, so one has $N=1$ in vacuum and $N<1$ everywhere inside. The lapse is thus not something we are free to choose. It is dictated by the metric. A tetrad with unit lapse, $e^0=\dd t$, is compatible with Eq.~\eqref{eq:PG} only in vacuum. Used inside matter it would impose $g_{tt}=1-\Phi^2$ instead of $\ee^\nu$, quietly discarding the gravitational redshift.

\subsection{Tetrad} 

A tetrad is a set of four one-forms $e^a=e^a{}_\mu\dd x^\mu$, labeled by the frame index $a=0,1,2,3$, such that $g_{\mu\nu}=\eta_{ab}e^a{}_\mu e^b{}_\nu$ with $\eta_{ab}={\rm diag}(1,-1,-1,-1)$. We take
\begin{equation}
e^0=N\,\dd t,\quad e^1=\dd r+\Phi\,\dd t,\quad e^2=r\,\dd\theta,\quad e^3=r\sin\theta\,\dd\varphi,
\label{eq:tetrad}
\end{equation}
which reproduces Eq.~\eqref{eq:PG} because $(e^0)^2-(e^1)^2=N^2\dd t^2-\dd r^2-2\Phi\dd t\dd r-\Phi^2\dd t^2$. The dual vectors $e_a=e_a{}^\mu\partial_\mu$, defined by $e^a(e_b)=\delta^a_b$, are obtained by inverting the $4\times4$ matrix $e^a{}_\mu$,
\begin{equation}
e_0=\frac1N(\partial_t-\Phi\,\partial_r),\quad e_1=\partial_r,\quad e_2=\frac1r\partial_\theta,\quad e_3=\frac{\partial_\varphi}{r\sin\theta},
\label{eq:dual}
\end{equation}
and the determinant of the metric is $\sqrt{-g}=\det(e^a{}_\mu)=Nr^2\sin\theta$. Physically, $e_0$ is the four-velocity of an observer falling freely from rest at infinity. The static fluid, on the other hand, has four-velocity $u\propto\partial_t$ normalized to $u\cdot u=1$, i.e.\ $u=\ee^{-\nu/2}\partial_t$. Writing $\partial_t=Ne_0+\Phi e_1$ from Eq.~\eqref{eq:dual}, we find $u=N\ee^{-\nu/2}(e_0+\tfrac{\Phi}{N}e_1)=\gamma(e_0+v\,e_1)$. This identifies $v$ as the speed of the fluid relative to the freely falling frame (the fluid moves \emph{outward}) and $\gamma$ as the corresponding Lorentz factor, consistent with Eq.~\eqref{eq:Nv}.

\subsection{Spin connection} 

The connection one-forms $\omega^a{}_b$ are determined by Cartan's first structure equation, $\dd e^a=-\omega^a{}_b\wedge e^b$, together with the antisymmetry $\omega_{ab}=-\omega_{ba}$, where $\omega_{ab}=\eta_{ac}\omega^c{}_b$~\cite{MTW,Nakahara}. Taking the exterior derivatives of Eq.~\eqref{eq:tetrad} and re-expressing $\dd t$ and $\dd r$ in terms of $e^0$ and $e^1$ gives, for instance, $\dd e^0=N'\dd r\wedge\dd t=(N'/N)e^1\wedge e^0$ and $\dd e^2=\dd r\wedge\dd\theta=\tfrac1r(e^1-\tfrac{\Phi}{N}e^0)\wedge e^2$. Solving the structure equations (Appendix~\ref{app:cartan}) gives
\begin{align}
\omega^0{}_1&=\frac{N'}{N}e^0-\frac{\Phi'}{N}e^1, &
\omega^0{}_2&=-\frac{\Phi}{Nr}e^2, & \omega^0{}_3&=-\frac{\Phi}{Nr}e^3,\nonumber\\
\omega^2{}_1&=\frac1r e^2, & \omega^3{}_1&=\frac1r e^3, & \omega^3{}_2&=\frac{\cot\theta}{r}e^3 .
\label{eq:omega}
\end{align}
Note that $\omega^0{}_{2}$ and $\omega^0{}_3$, proportional to $\Phi/r$, do not vanish. The shift couples to the angular directions, and one cannot restrict the calculation to the $(t,r)$ block.

The spinor covariant derivative is $\nabla_\mu\psi=(\partial_\mu+\Gamma_\mu)\psi$ with the Fock--Ivanenko coefficients $\Gamma_\mu=\tfrac14\omega_{ab\mu}\gamma^a\gamma^b$, where $\omega_{ab\mu}=\omega_{ab}(\partial_\mu)$ are the components of the connection one-forms and $\gamma^a$ are the flat-space Dirac matrices, $\{\gamma^a,\gamma^b\}=2\eta^{ab}$~\cite{BrillWheeler,ParkerToms}. The curved-space matrices are $\bar\gamma^\mu=e_a{}^\mu\gamma^a$. In the Dirac equation only the contraction $\bar\gamma^\mu\Gamma_\mu$ appears, and for it there is a general decomposition into a vector and an axial part, $\bar\gamma^\mu\Gamma_\mu=\tfrac12(\nabla_\mu e_a{}^\mu)\gamma^a+(\text{axial part})$, the axial part being proportional to the totally antisymmetrized frame components $\omega_{[abc]}$ with $\omega_{abc}=\omega_{ab}(e_c)$. Every non-zero component in Eq.~\eqref{eq:omega} has $c\in\{a,b\}$, so the axial part vanishes and only the divergence term survives,
\begin{equation}
\bar\gamma^\mu\Gamma_\mu=\frac12\frac{1}{\sqrt{-g}}\partial_\mu\big(\sqrt{-g}\,e_a{}^\mu\big)\gamma^a
=\frac12\Big(\frac{N'}{N}+\frac2r\Big)\gamma^1-\frac{1}{2N}\Big(\Phi'+\frac{2\Phi}{r}\Big)\gamma^0+\frac{\cot\theta}{2r}\gamma^2 ,
\label{eq:gG}
\end{equation}
where the three terms come from $e_1{}^r=1$, $e_0{}^r=-\Phi/N$ and $e_2{}^\theta=1/r$ respectively (Appendix~\ref{app:cartan} we also show how to obtain Eq.~\eqref{eq:gG} directly from the gamma-matrix products).

\subsection{Dirac Equation and Hamiltonian} 

The Dirac equation $(\ii\bar\gamma^\mu\nabla_\mu-m)\psi=0$ for a fermion of mass $m$ is $[\ii\gamma^ae_a{}^\mu\partial_\mu+\ii\bar\gamma^\mu\Gamma_\mu-m]\psi=0$. Inserting Eqs.~\eqref{eq:dual} and \eqref{eq:gG},
\begin{equation}
\ii\Big[\frac{\gamma^0}{N}\big(\partial_t-\Phi\,\partial_r\big)+\gamma^1\Big(\partial_r+\frac{N'}{2N}+\frac1r\Big)+\frac{\gamma^2}{r}\Big(\partial_\theta+\frac{\cot\theta}{2}\Big)
+\frac{\gamma^3}{r\sin\theta}\partial_\varphi-\frac{\gamma^0}{N}\Big(\frac{\Phi'}{2}+\frac{\Phi}{r}\Big)\Big]\psi=m\psi .
\label{eq:DE}
\end{equation}
To read off the Hamiltonian we multiply by $N\gamma^0$, use $(\gamma^0)^2=1$, and introduce the usual matrices $\bm\alpha=\gamma^0\bm\gamma$ and $\beta=\gamma^0$ (the symbol $\beta$ for the Dirac matrix appears only in this paragraph and in Eq.~\eqref{eq:H}, and should not be confused with the inverse temperature used from Sec.~\ref{sec:thermal} on). The result is the Schr\"odinger equation, $\ii\partial_t\psi=H\psi$, with
\begin{equation}
H=\tfrac12\{N,\bm\alpha\!\cdot\!\mathbf p\}+N\beta m-\tfrac12\{\Phi,p_r\},\qquad p_r=-\ii\Big(\partial_r+\frac1r\Big),
\label{eq:H}
\end{equation}
where $\{A,B\}=AB+BA$, $p_r$ is the radial momentum operator, and 
\begin{equation}
\bm\alpha\!\cdot\!\mathbf p=-\left[\alpha^1 \left(\partial_r+\frac1r \right)+\frac{\alpha^2}{r}\left(\partial_\theta+\frac{\cot\theta}{2}\right)+\frac{\alpha^3}{r\sin\theta}\partial_\phi \right] 
\end{equation}

is the flat-space Dirac operator written in the spherical frame. The anticommutators are exactly what the derivative terms of Eq.~\eqref{eq:DE} produce. For example, $\tfrac12\{\Phi,p_r\}=\Phi p_r-\tfrac{\ii}{2}\Phi'$ because $[p_r,\Phi]=-\ii\Phi'$, and $\Phi p_r=-\ii\Phi\partial_r-\ii\Phi/r$, so $-\tfrac12\{\Phi,p_r\}=\ii\Phi\partial_r+\ii(\tfrac12\Phi'+\Phi/r)$, which is the shift part of $N\gamma^0$ times Eq.~\eqref{eq:DE}.

This Hamiltonian is Hermitian with respect to the inner product $\int\psi^\dagger\psi\,r^2\dd r\,\dd\Omega$, as it has to be for probability to be conserved, and the shift enters in the symmetrized combination $\Phi\partial_r+\tfrac12\Phi'+\Phi/r$. Both the coefficient $\tfrac12$ of $\Phi'$ and the presence of $\Phi/r$ are forced by hermiticity. Integrating by parts with the measure $r^2\dd r$ one finds $(-\ii\Phi\partial_r)^\dagger=-\ii\Phi\partial_r-\ii(\Phi'+2\Phi/r)$, so that the only Hermitian combination is $-\ii\Phi\partial_r-\tfrac{\ii}{2}(\Phi'+2\Phi/r)=-\tfrac12\{\Phi,p_r\}$. A coefficient $\tfrac32$, or a missing $\Phi/r$, would give an operator that does not conserve $\int\psi^\dagger\psi\,r^2\dd r d\Omega$. In Schwarzschild slicing, and in vacuum, Eq.~\eqref{eq:DE} reduces to the familiar forms (Appendix~\ref{app:schw}). No approximation has been made so far. Equations~\eqref{eq:DE} and \eqref{eq:H} are exact.

\section{Thermal field theory in a static gravitational background}\label{sec:thermal}

\subsection{From the Hamiltonian to the Path Integral} 

The grand partition function is the operator trace
\begin{equation}
Z=\mathrm{Tr}\,\ee^{-\beta(H-\mu Q)},\qquad Q=\int\psi^\dagger\psi\,r^2\dd r\,\dd\Omega ,
\label{eq:Zdef}
\end{equation}
where $H$ is the Hamiltonian of Eq.~\eqref{eq:H}, the generator of translations along the Killing vector $\partial_t$, $Q$ is the conserved fermion number, and $\beta=1/T$ and $\mu$ are constants conjugate to the Killing time~\cite{Tolman,Klein}. In other words, $T$ and $\mu$ are the temperature and chemical potential measured by an observer at infinity, while \cite{Li}
\begin{equation}
T_\loc=\ee^{-\nu/2}T,\qquad \mu_\loc=\ee^{-\nu/2}\mu
\label{eq:TK}
\end{equation}
are the values measured by a static observer at radius $r$ (the Tolman--Klein laws, which we will recover below rather than assume).

A word on the formalism is needed here, because Sec.~\ref{sec:dirac} insisted on the hermiticity of $H$ while the evaluation of $Z$ below follows the path-integral method of Ref.~\cite{KapustaGale}, which starts from a Lagrangian. The two are the same calculation. The path integral is obtained from Eq.~\eqref{eq:Zdef} by inserting fermionic coherent states and splitting $\ee^{-\beta(H-\mu Q)}$ into many short imaginary-time steps. The result is a Grassmann integral over antiperiodic fields $\psi(\tau,\mathbf x)$, $\tau\in[0,\beta]$, with Euclidean action
\begin{equation}
S_E=\int_0^\beta\!\dd\tau\!\int\!r^2\dd r\,\dd\Omega\;\psi^\dagger\big(\partial_\tau+H-\mu\big)\psi ,
\label{eq:SE}
\end{equation}
built from the same $H$~\cite{KapustaGale,LeBellac}. The equivalence between the trace and the Grassmann integral holds only if $H$ is Hermitian. With a non-Hermitian operator the integral would still produce a number, but it would not be the trace of any density operator and its ``pressure" would not be a thermodynamic quantity. This is why the ordering terms $\tfrac12\Phi'$ and $\Phi/r$ of Eq.~\eqref{eq:H} matter even though, as we will see, they drop out of the leading-order result. Starting instead from the covariant Lagrangian $\sqrt{-g}\,\bar\psi(\ii\bar\gamma^\mu\nabla_\mu-m)\psi$ leads to the same Eq.~\eqref{eq:SE}, because $\sqrt{-g}\,\bar\psi\,\ii\bar\gamma^\mu\nabla_\mu\psi=Nr^2\sin\theta\,\psi^\dagger\gamma^0\,\ii\bar\gamma^\mu\nabla_\mu\psi$, and the factor $N$ cancels against the $1/N$ in front of $\gamma^0\partial_t$ in Eq.~\eqref{eq:DE}, leaving the flat measure $r^2\dd r\,\dd\Omega$ of the PG slice and the operator $\ii\partial_t-H$.

\subsection{Local-density Approximation} 

We evaluate $Z$ in a cell of coordinate volume $V$ (measured with the flat metric of the slice) around the radius $r$, treating $N(r)$ and $\Phi(r)$ as constants inside it. This is a local-density approximation (LDA), the relativistic cousin of the Thomas--Fermi approximation~\cite{BrackBhaduri}, and it can be improved systematically through a gradient expansion in
\begin{equation}
\epsilon_g\equiv\frac{\lambda_{\rm dB}}{L},\qquad \lambda_{\rm dB}=\frac1{p_F},\qquad \frac1L\sim\Big|\frac{N'}{N}\Big|,\ \Big|\frac{\Phi'}{\Phi}\Big|,\ \frac1r ,
\label{eq:epsg}
\end{equation}
where $L$ is the shortest length over which the metric functions change appreciably. Three features of this expansion deserve a comment. First, the terms proportional to $N'$ and $\Phi'$ in Eqs.~\eqref{eq:DE}--\eqref{eq:H} are precisely the $O(\epsilon_g)$ terms. We do not discard them by hand, they are the first correction, and they are what makes the Hamiltonian Hermitian. Second, first-order corrections to a scalar quantity vanish. Pressure and energy density are scalars under rotations and time reversal, whereas $N'\hat r$ and $\Phi'\hat r$ are vectors, with $\hat r$ the radial unit vector. The leading corrections to the local pressure are therefore $O(\epsilon_g^2)$, built from $N''$, $(N')^2$, $\Phi''$ and so on, that is, from the curvature of the metric, which is exactly what the RNC expansion of Sec.~\ref{sec:approaches} captures. Third, the numbers. For the neutron-star conditions of Sec.~\ref{sec:approaches}, $\epsilon_g=5\times10^{-20}$ and $\epsilon_g^2=2\times10^{-39}$, the same as $\Rc/p_F^2$.

It is worth pausing on what would change if $\epsilon_g$ were not small. As long as $\epsilon_g\lesssim10^{-2}$ the gradient expansion remains useful and the local EoS acquires calculable Weizs\"acker-like corrections of relative size $\epsilon_g^2$. Stars never get close. Electrons in a white dwarf of central density $10^6$~g\,cm$^{-3}$ have $p_F\simeq0.4$~MeV~\cite{ShapiroTeukolsky}, so with $L\sim10^4$~km one finds $\epsilon_g\sim5\times10^{-20}$, and thermal neutrinos in a protoneutron star at $T\simeq30$~MeV~\cite{Prakash97} have $\lambda_{\rm dB}\simeq1/(3T)\simeq2$~fm and $\epsilon_g\sim2\times10^{-19}$. The expansion breaks down only when $\epsilon_g\sim1$. Then the single-particle spectrum becomes discrete and depends on the global geometry, the stress tensor becomes non-local and anisotropic, and the very notion of a local EoS is lost. One instead would has to solve the bound-state problem in the given metric and live with shell and finite-size effects\footnote{This regime is realized not in NSs but, for instance, by ultralight bosonic dark matter with $m\sim10^{-22}$~eV and $\lambda_{\rm dB}\sim$~kpc in galactic cores, thus replacing the fluid description~\cite{HuBarkanaGruzinov,HuiOstriker}, or by matter at Planckian curvature.}. The derivative expansion of Ref.~\cite{Mandal2025} has the same domain of validity, its expansion parameter $\Rc\lambda_{\rm dB}^2$ being nothing but $\epsilon_g^2$.

\subsection{Partition Function} 

Inside the cell we expand the field in plane waves on the flat slice,
\[
\psi(\tau,\mathbf x)=\frac{1}{\sqrt V}\sum_{n,\mathbf p}\ee^{\ii(\omega_n\tau+\mathbf p\cdot\mathbf x)}\,\tilde\psi_n(\mathbf p),
\]
with fermionic Matsubara frequencies $\omega_n=(2n+1)\pi T$, $n\in\mathbb Z$, enforcing antiperiodicity in $\tau$~\cite{KapustaGale}. The radial derivative acts as
\begin{equation}
\partial_r\,\ee^{\ii\mathbf p\cdot\mathbf x}=\ii\,(\mathbf p\!\cdot\!\hat r)\,\ee^{\ii\mathbf p\cdot\mathbf x}=\ii p\cos\theta_p\,\ee^{\ii\mathbf p\cdot\mathbf x},
\label{eq:dr}
\end{equation}
where $p=|\mathbf p|$ and $\theta_p$ is the angle between $\mathbf p$ and the radial direction of the cell, and not as $\ii p$. Setting $\cos\theta_p=1$ would amount to assuming that every particle moves radially. With $\partial_\tau\to\ii\omega_n$ and $p_r\to p\cos\theta_p$, and using $\int_0^\beta\dd\tau\,\ee^{\ii(\omega_n-\omega_{n'})\tau}=\beta\delta_{nn'}$, the action \eqref{eq:SE} becomes $S_E=\sum_n\sum_{\mathbf p}\tilde\psi^\dagger_n(\mathbf p)\,\mathcal D\,\tilde\psi_n(\mathbf p)$ with the $4\times4$ matrix $\mathcal D=\beta[\ii\omega_n-\mu_{\rm eff}(\mathbf p)+N(\bm\alpha\!\cdot\!\mathbf p+\beta m)]$ and
\begin{equation}
\mu_{\rm eff}(\mathbf p)=\mu+\Phi\,\mathbf p\!\cdot\!\hat r=\mu+\Phi p\cos\theta_p ,
\label{eq:mueff}
\end{equation}
a momentum-dependent Doppler term rather than a position-dependent potential\footnote{The analogy with an electrochemical potential, sometimes invoked, is misleading.}. The Grassmann integral gives $Z=\prod_{n,\mathbf p}\det\mathcal D$~\cite{KapustaGale}. The matrix $\bm\alpha\!\cdot\!\mathbf p+\beta m$ is traceless and squares to $\omega_p^2$, with $\omega_p=\sqrt{p^2+m^2}$, so its eigenvalues are $\pm\omega_p$, each doubly degenerate. Writing $a=\ii\omega_n-\mu_{\rm eff}$, the determinant is $\beta^4(a+N\omega_p)^2(a-N\omega_p)^2=\beta^4(a^2-N^2\omega_p^2)^2$, and since $a^2=-(\omega_n+\ii\mu_{\rm eff})^2$,
\begin{equation}
\ln Z=2\sum_n\sum_{\mathbf p}\ln\beta^2\big[(\omega_n+\ii\mu_{\rm eff})^2+N^2\omega_p^2\big].
\label{eq:lnZmats}
\end{equation}
The Matsubara sum is performed by differentiating with respect to $E\equiv N\omega_p$, which gives $\sum_n[(E-\mu_{\rm eff}+\ii\omega_n)^{-1}+(E+\mu_{\rm eff}-\ii\omega_n)^{-1}]$, using $\sum_n(x+\ii\omega_n)^{-1}=\tfrac{\beta}{2}\tanh\tfrac{\beta x}{2}$ and integrating back~\cite{KapustaGale}. The result is $\beta E+\ln(1+\ee^{-\beta(E-\mu_{\rm eff})})+\ln(1+\ee^{-\beta(E+\mu_{\rm eff})})$ up to an $E$-independent constant. Dropping the vacuum term $\beta E$ and replacing $\sum_{\mathbf p}\to V\!\int\!\dd^3p/(2\pi)^3$,
\begin{equation}
\ln Z=2V\!\int\!\frac{\dd^3p}{(2\pi)^3}\Big[\ln\big(1+\ee^{-\beta(N\omega_p-\Phi p\cos\theta_p-\mu)}\big)
+\ln\big(1+\ee^{-\beta(N\omega_p+\Phi p\cos\theta_p+\mu)}\big)\Big].
\label{eq:lnZgen}
\end{equation}
The first term is the particle contribution and the second the antiparticle one. In the second term we may relabel $\mathbf p\to-\mathbf p$, which flips $\cos\theta_p\to-\cos\theta_p$. Physically, an antiparticle of momentum $\mathbf q$ has energy $N\omega_q-\Phi\,\mathbf q\!\cdot\!\hat r$, with the \emph{same} sign of the shift as a particle, as a Doppler term must. We arrive at
\begin{equation}
\ln Z=2V\!\int\!\frac{\dd^3p}{(2\pi)^3}\sum_{\pm}\ln\big(1+\ee^{-\beta(E_{\mathbf p}\mp\mu)}\big),\qquad
E_{\mathbf p}=N\omega_p-\Phi p\cos\theta_p .
\label{eq:lnZ}
\end{equation}
The dispersion is anisotropic. At $T=0$ the occupied region $E_{\mathbf p}<\mu$ is an off-center ellipsoid bounded by
\begin{equation}
p_F(c)=\frac{\mu\Phi c+N\sqrt{\mu^2-m^2(N^2-\Phi^2c^2)}}{N^2-\Phi^2c^2},\qquad c=\cos\theta_p ,
\label{eq:pFc}
\end{equation}
which follows from squaring $N\omega_p=\mu+\Phi pc$ and solving the resulting quadratic equation in $p$.

\subsection{The Shift is a Lorentz Boost} 

We now come to the central result of the paper. For any $m$, $T$ and $\mu$, and with the local variables of Eq.~\eqref{eq:TK},
\begin{equation}
\ln Z=\beta N V\,P_\flt(T_\loc,\mu_\loc),
\label{eq:main}
\end{equation}
where
\begin{equation}
P_\flt(T,\mu)=2T\!\int\!\frac{\dd^3p}{(2\pi)^3}\sum_\pm\ln\big(1+\ee^{-(\omega_p\mp\mu)/T}\big)
\label{eq:Pflat}
\end{equation}
is the pressure of the same gas in flat space. The derivation takes a few lines. Let $v=\Phi/N$ and $\gamma=N\ee^{-\nu/2}$ as in Eq.~\eqref{eq:Nv}, and write $p_\parallel=\mathbf p\!\cdot\!\hat r$ for the radial momentum. Change integration variables through a Lorentz boost along $\hat r$ with velocity $v$,
\begin{equation}
\omega_p=\gamma(\omega_{p'}+vp'_\parallel),\qquad p_\parallel=\gamma(p'_\parallel+v\omega_{p'}),\qquad \mathbf p_\perp=\mathbf p'_\perp ,
\label{eq:boost}
\end{equation}
which preserves the mass shell, $\omega_{p'}=\sqrt{p'^2+m^2}$. Then
\begin{equation}
N\omega_p-\Phi p_\parallel=N\gamma(1-v^2)\,\omega_{p'}=\frac N\gamma\,\omega_{p'}=\ee^{\nu/2}\omega_{p'} .
\label{eq:boostE}
\end{equation}
The combination $\dd^3p/\omega_p$ is Lorentz invariant~\cite{Weinberg}, so $\dd^3p=(\omega_p/\omega_{p'})\dd^3p'=\gamma(1+vp'_\parallel/\omega_{p'})\dd^3p'$. The term odd in $p'_\parallel$ integrates to zero because, after Eq.~\eqref{eq:boostE}, the rest of the integrand depends only on $|\mathbf p'|$. Hence, for any function $F$,
\begin{equation}
\int\!\dd^3p\,F(N\omega_p-\Phi p_\parallel)=\gamma\!\int\!\dd^3p'\,F(\ee^{\nu/2}\omega_{p'}),
\label{eq:boostint}
\end{equation}
and this applies to both signs of $\mu$ in Eq.~\eqref{eq:lnZ}. Finally, $\beta\ee^{\nu/2}\omega_{p'}=\omega_{p'}/T_\loc$ and $\beta\mu=\mu_\loc/T_\loc$, so the remaining integral is $P_\flt(T_\loc,\mu_\loc)/T_\loc$ by Eq.~\eqref{eq:Pflat}, and $\ln Z=\gamma VP_\flt/T_\loc=\beta\gamma\ee^{\nu/2}VP_\flt=\beta NVP_\flt$, which is Eq.~\eqref{eq:main}. The appearance of $T_\loc$ and $\mu_\loc$ is the Tolman--Klein redshift, derived here rather than postulated.

Several consequences follow at once. With several conserved charges the same steps go through with $\mu_{i,\loc}=\ee^{-\nu/2}\mu_i$, so Klein's law holds for every species and every condition of chemical equilibrium is the flat one. The number density per unit coordinate volume is $n^{\rm coord}=\partial_{\mu}(T\ln Z/V)=N\ee^{-\nu/2}\,\partial P_\flt/\partial\mu_\loc=\gamma\,n_\loc$, where $n_\loc$ is the flat-space density at the local chemical potential. The factor $\gamma$ is the Lorentz contraction between the slice volume and the proper volume of the static observers. Finally, $T\ln Z/V=NP_\loc$ is \emph{not} the pressure. The physical pressure and energy density are the eigenvalues of $T^{\mu\nu}$ in the rest frame of the fluid, $P_\loc=P_\flt(T_\loc,\mu_\loc)$ and $\varepsilon_\loc=\varepsilon_\flt(T_\loc,\mu_\loc)$. In the freely falling frame the stress tensor of the static fluid is that of a boosted perfect fluid~\cite{RezzollaZanotti}, $T^{ab}=(\varepsilon+P)u^au^b-P\eta^{ab}$ with $u^a=\gamma(1,v,0,0)$, so that the radial component $T^{11}=P+(\varepsilon+P)\gamma^2v^2$ differs from the tangential one $T^{22}=P$. An "isotropic pressure" read off from $\ln Z$ in that frame has no meaning.

\subsection{Why the slicing and the tetrad do not matter?} 

A natural objection is that we have made choices, PG rather than Schwarzschild time, a freely falling rather than a static tetrad, and that another choice might yield a different thermodynamics. It cannot, for three reasons. First, $Z$ is defined by the Killing vector, not by the coordinates. Equation~\eqref{eq:Zdef} involves the generator $H$ of translations along the timelike Killing vector $\xi=\partial_t$ and the conserved charge $Q$. Both are geometric: $H=\int_\Sigma T^{\mu\nu}\xi_\nu\dd\Sigma_\mu$ and $Q=\int_\Sigma J^\mu\dd\Sigma_\mu$ over any Cauchy surface $\Sigma$, with $J^\mu$ the conserved current, and the values are independent of $\Sigma$ by conservation~\cite{Wald}. Going from Schwarzschild to PG time is $t=\bar t+f(r)$, which leaves $\partial_t=\partial_{\bar t}$ untouched. The slices differ, $H$ and $Q$ do not. We stress that lapse and shift are not independent choices either. Once the slicing is fixed, $N$ and $\Phi$ follow from the metric (for PG slicing through Eqs.~\eqref{eq:PG}--\eqref{eq:Nv}, for Schwarzschild slicing $N=\ee^{\nu/2}$, $\Phi=0$, $g_{rr}=-\ee^\lambda$). What one may not do is pick them at will, e.g.\ $N=1$ inside matter. That describes a different spacetime.

Second, the tetrad is a gauge choice. A local Lorentz transformation $\Lambda(x)$ of the tetrad acts on $\psi$ through the spinor representation $S(\Lambda)$, a unitary change of basis in the one-particle Hilbert space that commutes with $H$ because the Dirac operator is local-Lorentz covariant~\cite{ParkerToms}. A trace is blind to a change of basis, so $Z$ is tetrad independent. In the freely falling tetrad the spectrum is labeled by $E_{\mathbf p}=N\omega_p-\Phi p\cos\theta_p$. In the static tetrad it is labeled by $\ee^{\nu/2}\omega_{p'}$, Tolman's form. The two labelings are related by the boost of Eq.~\eqref{eq:boost}, which is all that the derivation of Eq.~\eqref{eq:main} does.

Third, the local observables are frame independent. $P_\loc$ and $\varepsilon_\loc$ are eigenvalues of $T^{\mu\nu}$ and can be computed in any frame and transformed afterwards. In the freely falling frame the fluid moves with velocity $v$ and $T^{ab}$ is that of a boosted perfect fluid. In the fluid frame it is diagonal. Either way the eigenvalues are $P_\flt(T_\loc,\mu_\loc)$ and $\varepsilon_\flt(T_\loc,\mu_\loc)$.

The practical lesson is simple. Any dependence of a thermodynamic quantity on $N$, $\Phi$ or on the tetrad beyond the redshift $\ee^{\nu/2}$ and the volume Jacobian $\gamma$ signals a mistake, and in our experience the mistake is one of three: a non-Hermitian Hamiltonian, a tetrad that does not reproduce the metric, or the replacement $\mathbf p\!\cdot\!\hat r\to|\mathbf p|$.

\section{Limiting cases for compact-star scenarios}\label{sec:limits}

\subsection{Massless Fermions at $\mu\ne0$, $T\ne0$}

For $m=0$ the energy is $E_{\mathbf p}=p(N-\Phi c)$ with $c=\cos\theta_p$, and the substitution $x=\beta p(N-\Phi c)$, $y=\beta\mu$ in Eq.~\eqref{eq:lnZ} factorizes the angular integral which represents an average over the angles $\theta$,
\begin{align}
\ln Z&=\frac{V}{\pi^2\beta^3}\big\langle(N-\Phi c)^{-3}\big\rangle_c\,[I_1+I_2],\nonumber\\
\big\langle(N-\Phi c)^{-3}\big\rangle_c&\equiv\frac12\int_{-1}^{1}\frac{\dd c}{(N-\Phi c)^3}=\frac{N}{(N^2-\Phi^2)^2}=N\ee^{-2\nu},
\label{eq:angular}
\end{align}
where $I_{1,2}=\int_0^\infty\dd x\,x^2\ln(1+\ee^{-x\pm y})$ are the particle and antiparticle integrals. Because they share the same angular factor, only the combination $I_1+I_2=y^4/12+\pi^2y^2/6+7\pi^4/180$ appears, which is known in closed form~\cite{LandauLifshitzSP,KapustaGale}. Therefore
\begin{equation}
\ln Z=\beta NV\Big[\frac{\mu_\loc^4}{12\pi^2}+\frac{\mu_\loc^2T_\loc^2}{6}+\frac{7\pi^2T_\loc^4}{180}\Big],
\label{eq:massless}
\end{equation}
in agreement with Eq.~\eqref{eq:main}. Two things are worth noticing. The angular factor is even in $\Phi$. At $N=1$, $\langle(1-\Phi c)^{-3}\rangle=(1-\Phi^2)^{-2}=1+2\Phi^2+\dots$, whereas the replacement $\mathbf p\!\cdot\!\hat r\to|\mathbf p|$ would have given $(1-\Phi)^{-3}=1+3\Phi+\dots$, linear in the shift. And the factor is not a correction at all. $N\ee^{-2\nu}\mu^4=N\mu_\loc^4$ is simply the redshifted chemical potential times the volume Jacobian.

\subsection{Degenerate Massive Gas} 

At $T=0$ the occupied region is the ellipsoid~\eqref{eq:pFc}, and the coordinate density is
\[
n^{\rm coord}=\frac{1}{6\pi^2}\int_{-1}^1\dd c\,p_F^3(c)=\gamma\,\frac{(\mu_\loc^2-m^2)^{3/2}}{3\pi^2},
\]
as it must by the general result $n^{\rm coord}=\gamma n_\loc$. With $k_F\equiv\sqrt{\mu_\loc^2-m^2}$ and $\omega_F\equiv\mu_\loc$ one recovers the textbook local expressions for two spin states~\cite{Glendenning,ShapiroTeukolsky},
\begin{align}
n_\loc&=\frac{k_F^3}{3\pi^2},\qquad
P_\loc=\frac{1}{24\pi^2}\Big[(2k_F^3-3m^2k_F)\omega_F+3m^4\ln\frac{k_F+\omega_F}{m}\Big],\nonumber\\
\varepsilon_\loc&=\frac{1}{8\pi^2}\Big[(2k_F^3+m^2k_F)\omega_F-m^4\ln\frac{k_F+\omega_F}{m}\Big],
\label{eq:freegas}
\end{align}
For a pure neutron gas this is the Oppenheimer--Volkoff EoS, and the maximum mass stays at $\simeq0.7\,\Msun$.

\subsection{Free $npe$ gas in $\beta$ Equilibrium} 

Consider neutrons, protons and electrons with Fermi momenta $k_n$, $k_p$, $k_e$ and chemical potentials $\mu_n$, $\mu_p$, $\mu_e$. Since all local chemical potentials are redshifted by the same factor, the local equilibrium conditions are the flat ones: $\mu_n=\mu_p+\mu_e$ from the reaction $n\leftrightarrow p+e+\bar\nu_e$ with free-streaming neutrinos, $k_p=k_e$ from charge neutrality, $n_B=(k_n^3+k_p^3)/3\pi^2$ for the baryon density, and $P=\sum_iP_i$, $\varepsilon=\sum_i\varepsilon_i$ from Eq.~\eqref{eq:freegas}. Each species obeys $\ln Z_i=\beta NVP_i(T_\loc,\mu_{i,\loc})$, so the stationarity of $\ln Z$ with respect to the composition at fixed $n_B$ and charge does not involve $N$ or $\Phi$.

\subsection{Polytropes} 

The non-relativistic ($k_F\ll m$, $P\propto n^{5/3}$) and ultra-relativistic ($k_F\gg m$, $P\propto n^{4/3}$) limits of Eq.~\eqref{eq:freegas} hold in local variables with the flat-space proportionality constant. Thus, white dwarfs which use this type of EoS are not affected by the curvature terms \cite{Glendenning}.

\subsection{MIT bag Model with QCD corrections} 

For massless $u,d,s$ quarks (degeneracy 6 per flavor, i.e.\ three times the two spin states) with chemical potentials $\mu_f$, the flat grand potential gives $P=\sum_f\mu_f^4/(4\pi^2)-B$, where $B$ is the bag constant~\cite{Chodos,FarhiJaffe}. With perturbative corrections and equal chemical potentials this becomes $P=({3a_4}/{4\pi^2})\mu^4-B_{\rm eff}$, where $a_4<1$ encodes the strong-coupling correction and $B_{\rm eff}$ an effective bag constant~\cite{Fraga}. The bag constant is a vacuum energy density, i.e.\ a scalar in the local frame, so $P_\loc=(\varepsilon_\loc-4B_{\rm eff})/3$ independently of $N$ and $\Phi$.

\section{Interacting case: \\Walecka model for \texorpdfstring{$npe$}{npe} matter}\label{sec:walecka}

We consider nucleons $\psi=(\psi_p,\psi_n)^T$ of mass $m_N$, electrons $\psi_e$ of mass $m_e$, and the scalar $\sigma$, vector $\omega_\mu$ and isovector $\rho^a_\mu$ mesons of masses $m_\sigma$, $m_\omega$, $m_\rho$ and couplings $g_\sigma$, $g_\omega$, $g_\rho$, minimally coupled to the metric~\eqref{eq:PG}~\cite{Walecka74,SerotWalecka,Glendenning}:
\begin{align}
\mathcal L&=\bar\psi\big[\ii\bar\gamma^\mu\nabla_\mu-m_N+g_\sigma\sigma-g_\omega\bar\gamma^\mu\omega_\mu-\tfrac12g_\rho\bar\gamma^\mu\bm\tau\!\cdot\!\bm\rho_\mu\big]\psi
+\bar\psi_e(\ii\bar\gamma^\mu\nabla_\mu-m_e)\psi_e\nonumber\\
&\quad+\tfrac12(\nabla_\mu\sigma\nabla^\mu\sigma-m_\sigma^2\sigma^2)
-\tfrac14\Omega_{\mu\nu}\Omega^{\mu\nu}+\tfrac12m_\omega^2\omega_\mu\omega^\mu-\tfrac14\bm R_{\mu\nu}\!\cdot\!\bm R^{\mu\nu}+\tfrac12m_\rho^2\bm\rho_\mu\!\cdot\!\bm\rho^\mu ,
\label{eq:Lwalecka}
\end{align}
where $\bm\tau$ are the isospin Pauli matrices and $\Omega_{\mu\nu}$, $\bm R_{\mu\nu}$ the field strengths of $\omega_\mu$ and $\bm\rho_\mu$. Setting $g_\rho=0$ recovers the original $\sigma\omega$ model. The meson field equations in the star are, schematically, $(\Box+m_\sigma^2)\sigma=g_\sigma n_s$ and $(\Box+m_\omega^2)\omega^\mu=g_\omega J_B^\mu$, where $\Box$ is the covariant d'Alembertian, $n_s=\langle\bar\psi\psi\rangle$ the nucleon scalar density and $J_B^\mu=\langle\bar\psi\bar\gamma^\mu\psi\rangle$ the baryon current. In the mean-field approximation the fields are replaced by their expectation values $\bar\sigma$, $\bar\omega^\mu$, $\bar\rho^{3\mu}$. In flat space these are constants. In the star they vary with $r$ on the scale $L$ of the density profile, and one should ask whether the derivative terms matter. For a static field $\Box\bar\sigma=-\ee^{-\lambda}[\bar\sigma''+(\dots)\bar\sigma']\sim\bar\sigma/L^2$, so
\begin{equation}
\frac{|\Box\bar\sigma|}{m_\sigma^2\bar\sigma}\sim\frac{1}{(m_\sigma L)^2}=\Big(\frac{\lambda_\sigma}{L}\Big)^2\simeq\Big(\frac{0.4\ {\rm fm}}{10^{19}\ {\rm fm}}\Big)^2\simeq10^{-39},
\label{eq:mesongrad}
\end{equation}
where $\lambda_\sigma=1/m_\sigma=0.39$~fm for the $m_\sigma=500$~MeV of the Walecka model~\cite{SerotWalecka}, and likewise for $\omega$ and $\rho$, whose Compton wavelengths are $0.25$~fm for $m_\omega=783$~MeV and $m_\rho=775$~MeV~\cite{PDG}. The meson Compton wavelengths are the ranges of the nuclear force, so this estimate is the quantitative form of the HTWW remark that the strong interaction is short ranged. We do \emph{not} drop the mean fields, which are of order $100$~MeV and essential. We drop only their gradients, to the same accuracy $\epsilon_g^2$ as in Sec.~\ref{sec:thermal}. 

At each $r$ the mean fields are then algebraic functions of the local densities, exactly as in flat space,
\begin{equation}
\bar\sigma=\frac{g_\sigma}{m_\sigma^2}n_s,\qquad \bar\omega^\mu=\frac{g_\omega}{m_\omega^2}J_B^\mu,\qquad \bar\rho^{3\mu}=\frac{g_\rho}{m_\rho^2}J_3^\mu ,
\label{eq:mesons}
\end{equation}
with $J_3^\mu$ the isospin current.

The vector mean fields are four-vectors proportional to currents, and in equilibrium $J_B^\mu=n_Bu^\mu$ with $u^\mu$ the fluid four-velocity, so $\bar\omega^\mu=\bar\omega\,u^\mu$ with $\bar\omega=g_\omega n_B/m_\omega^2$. In the freely falling tetrad $u^a=\gamma(1,v,0,0)$, and the mean field has a \emph{spatial} component $\bar\omega^1=\gamma v\bar\omega$ next to $\bar\omega^0=\gamma\bar\omega$. Keeping $\bar\omega^0$ alone would break covariance. Since every ingredient is covariant, the cleanest procedure is to solve the mean-field problem in the comoving (static) frame, where $\bar\omega^a=(\bar\omega,0,0,0)$ and similarly $\bar\rho^{3a}=(\bar\rho,0,0,0)$. There the nucleon dispersion is $\ee^{\nu/2}[\sqrt{k^2+m^{*2}}+g_\omega\bar\omega\pm\tfrac12g_\rho\bar\rho]$, with $k$ the momentum measured by the static observer, $m^*=m_N-g_\sigma\bar\sigma$ the effective mass and the upper (lower) sign for protons (neutrons), and all quantities are those of the flat Walecka model evaluated at $\mu_{i,\loc}=\ee^{-\nu/2}\mu_i$. The freely falling-frame quantities then follow from the boost of Eq.~\eqref{eq:boost}. One may also work directly in the freely falling frame. The occupied region of each species is the ellipsoid~\eqref{eq:pFc} with $m\to m^*$ and the vector self-energies boosted accordingly, and the result is the same.

Thus, even the fully interacting case is the same as the flat-space Walecka model. The derivation of Eq.~\eqref{eq:main} extends to the mean-field Hamiltonian, which is a sum of single-particle Dirac Hamiltonians with constant scalar and vector self-energies plus $c$-number field energies that are scalars in the comoving frame, so $\ln Z=\beta NV\,P_{\rm Walecka}(T_\loc,\{\mu_{i,\loc}\})$, with $P_{\rm Walecka}$ the flat-space mean-field pressure~\cite{SerotWalecka}.

\section{Consequences for compact stars}\label{sec:stars}

\subsection{Structure Equations} 

Because the local EoS is the flat one, the stress tensor is $T^{\mu\nu}=(\varepsilon+P)u^\mu u^\nu-Pg^{\mu\nu}$ with $\varepsilon=\varepsilon_\flt(\mu_\loc)$ and $P=P_\flt(\mu_\loc)$ at $T=0$, and the radial component of $\nabla_\mu T^{\mu\nu}=0$ gives $\dd P/\dd r=-\tfrac12(\varepsilon+P)\nu'$. Together with the Einstein equations this yields the TOV system~\cite{Tolman39,OV} ($G=1$),
\begin{equation}
\frac{\dd P}{\dd r}=-\frac{(\varepsilon+P)(m+4\pi r^3P)}{r(r-2m)},\qquad
\frac{\dd m}{\dd r}=4\pi r^2\varepsilon,\qquad
\frac{\dd\nu}{\dd r}=-\frac{2}{\varepsilon+P}\frac{\dd P}{\dd r},
\label{eq:TOV}
\end{equation}
to be integrated from $m(0)=0$, $P(0)=P_c$ out to the surface $P(R)=0$, with $\nu(R)=\ln(1-2M/R)$ to match the exterior Schwarzschild solution. Inserting the Gibbs--Duhem relation $\dd P=n\,\dd\mu_\loc$ and $\varepsilon+P=\mu_\loc n$ into the first equation gives Klein's law,
\begin{equation}
\frac{\dd\mu_\loc}{\dd r}=-\mu_\loc\frac{\nu'}{2}\quad\Longleftrightarrow\quad \ee^{\nu/2}\mu_\loc=\mu=\text{const},
\label{eq:klein}
\end{equation}
which may replace the pressure equation whenever $P(\mu)$ is known: $\dd\mu_i/\dd r=-\mu_i(m+4\pi r^3P)/[r(r-2m)]$, with $\nu'/2$ playing the role of the general-relativistic gravitational acceleration. The PG shift of Sec.~\ref{sec:dirac} is an output of the solution, $\Phi^2=\ee^\nu\,2m(r)/(r-2m(r))$, not an extra input.

Assuming for a moment that the EoS did depend explicitly on the shift, $P=P(\mu_\loc;\Phi(r))$. Then $\dd P/\dd r=n\,\dd\mu_\loc/\dd r+(\partial_\Phi P)\Phi'$, and with Klein's law $\dd P/\dd r=-\tfrac12(\varepsilon+P)\nu'+(\partial_\Phi P)\Phi'$, which is incompatible with $\nabla_\mu T^{\mu\nu}=0$ unless $\partial_\Phi P=0$. Such an EoS could therefore not simply be inserted into Eqs.~\eqref{eq:TOV}. The hydrostatic equation itself would have to change, and $\varepsilon$ could no longer be obtained from $\varepsilon=\mu\partial_\mu P-P$, which presupposes no explicit $r$ dependence. This is the content of Ref.~\cite{Li}. Equation~\eqref{eq:main} shows how it comes about microscopically.

\subsection{Numerical Test with the Metric Functions of the Star}\label{sec:numtest}

Equation~\eqref{eq:main} can be put to a direct numerical test in which the flat-space EoS is never used. We integrate $\dd m/\dd r=4\pi r^2\varepsilon$ together with Klein's law~\eqref{eq:klein}, and at every radial step we compute the thermodynamic quantities from the momentum integrals of the freely falling frame, with the anisotropic dispersion $E_{\mathbf p}$ of Eq.~\eqref{eq:lnZ} and the lapse and shift of the star that is being built. At $T=0$ the occupied region of a species of mass $m$ and chemical potential $\mu$ is the ellipsoid~\eqref{eq:pFc}, and its pressure $P$, number density $n$ and scalar density $n_s$ are
\begin{equation}
P=\frac{2}{N}\int_{E_{\mathbf p}<\mu}\frac{\dd^3p}{(2\pi)^3}\,\big(\mu-E_{\mathbf p}\big),\qquad
n=\frac{2}{\gamma}\int_{E_{\mathbf p}<\mu}\frac{\dd^3p}{(2\pi)^3},\qquad
n_s=2\int_{E_{\mathbf p}<\mu}\frac{\dd^3p}{(2\pi)^3}\,\frac{m}{\omega_p},
\label{eq:PGints}
\end{equation}
that is, $P=T\ln Z/(NV)$ from Eq.~\eqref{eq:lnZ}, $n=n^{\rm coord}/\gamma$, and the Lorentz-invariant scalar density, which is needed only for the Walecka model. The energy density follows from the Euler relation~\eqref{eq:thermo}, $\varepsilon=\sum_i\mu_{i,\loc}n_i-P$. Only ratios of metric functions enter these integrals. Dividing the condition $E_{\mathbf p}<\mu$ by $\ee^{\nu/2}$ turns it into $\gamma\,\omega_p-\sqrt{\gamma^2-1}\,p\cos\theta_p<\mu_\loc$ with $\gamma=\ee^{\lambda/2}=[1-2m(r)/r]^{-1/2}$, so the integrals at radius $r$ require $m(r)$ and $\mu_\loc(r)$ only, and the additive constant in $\nu$ is fixed at the end by the matching condition $\nu(R)=\ln(1-2M/R)$. The angular and radial integrals in Eq.~\eqref{eq:PGints} are evaluated through a Gauss--Legendre integrator.

We apply this procedure to three models. The first is the degenerate neutron gas of Eq.~\eqref{eq:freegas} with the neutron mass $m_n=939.565$~MeV~\cite{PDG}, the case studied by Oppenheimer and Volkoff~\cite{OV}. The second is the MIT bag model of Sec.~\ref{sec:limits} with massless $u$, $d$, $s$ quarks at a common chemical potential and $B^{1/4}=145$~MeV~\cite{FarhiJaffe}. The third is the $\sigma\omega\rho$ Walecka model of Sec.~\ref{sec:walecka} for $npe$ matter in $\beta$ equilibrium, with $m_N=939$~MeV, the electron mass $m_e=0.511$~MeV~\cite{PDG} and the couplings $C_\sigma^2\equiv(g_\sigma m_N/m_\sigma)^2=266.9$ and $C_\omega^2\equiv(g_\omega m_N/m_\omega)^2=195.7$ of Ref.~\cite{Walecka74}. For symmetric nuclear matter this set gives saturation at a Fermi momentum $k_F^{(0)}=1.42$~fm$^{-1}$, i.e.\ at a baryon density $n_{\rm sat}=0.194$~fm$^{-3}$, with a binding energy of $15.8$~MeV per nucleon and $m^*/m_N=0.556$, as in Ref.~\cite{Walecka74}. The isovector coupling is fixed by the symmetry energy $a_{\rm sym}=32.5$~MeV~\cite{Glendenning} through $a_{\rm sym}=k_F^{(0)2}/(6\sqrt{k_F^{(0)2}+m^{*2}})+(g_\rho/m_\rho)^2n_{\rm sat}/8$~\cite{SerotWalecka,Glendenning}, which gives $(g_\rho/m_\rho)^2=2.17$~fm$^2$. In the Walecka case the mean-field equations~\eqref{eq:mesons}, charge neutrality and $\beta$ equilibrium are solved at every radius with the densities of Eq.~\eqref{eq:PGints}, the vector self-energies being evaluated in the comoving frame as explained in Sec.~\ref{sec:walecka}. No crust is added. Uniform matter is used down to $n_B=10^{-3}$~fm$^{-3}$, so the radii of low-mass Walecka stars are only indicative.

\begin{figure}[t]
\includegraphics[width=\textwidth]{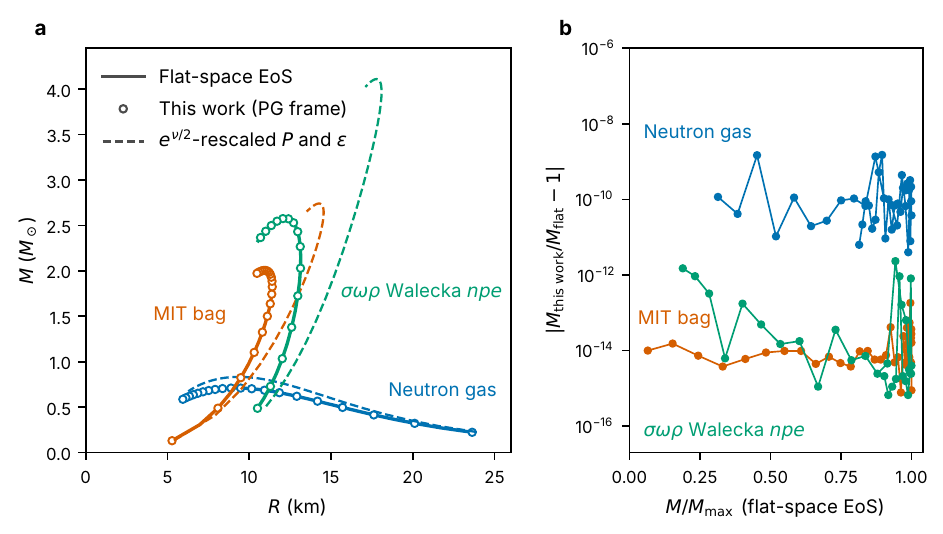}
\caption{(a) Mass--radius relations for the degenerate neutron gas, the MIT bag model ($B^{1/4}=145$~MeV) and the $\sigma\omega\rho$ Walecka model for $npe$ matter. Solid lines use the flat-space EoS in the TOV equations~\eqref{eq:TOV}. Circles are obtained from the Painlev\'e--Gullstrand integrals~\eqref{eq:PGints} (PG frame) with the lapse and shift of each star and never use the flat-space EoS. Dashed lines show what happens when $T\ln Z/V$ in static slicing is used as the pressure, i.e.\ when pressure and energy density are multiplied by $\ee^{\nu/2}$ as in Eq.~\eqref{eq:HM}. The sequences are continued beyond the maximum mass. (b) Relative difference between the masses obtained with the Painlev\'e--Gullstrand integrals and with the flat-space EoS for stars of equal central chemical potential. The differences are set by the tolerances of the numerical integrations.}
\label{fig:MR}
\end{figure}

\begin{table}[t]
\begin{ruledtabular}
\begin{tabular}{lcccccccc}
 & \multicolumn{4}{c}{Flat-space EoS} & This work & \multicolumn{3}{c}{$\ee^{\nu/2}$-rescaled, Eq.~\eqref{eq:HM}}\\
Model & $M_{\max}$ & $R$ & $\varepsilon_c$ & $2GM_{\max}/R$ & $|\delta M|/M$ & $M_{\max}$ & $R$ & Change\\
\colrule
Neutron gas & 0.710 & 9.16 & 2359 & 0.229 & $4\times10^{-9}$ & 0.833 & 9.36 & $+17\%$\\
MIT bag & 2.005 & 10.94 & 1108 & 0.541 & $<10^{-13}$ & 2.741 & 14.27 & $+37\%$\\
Walecka $npe$ & 2.578 & 12.21 & 985 & 0.624 & $<10^{-13}$ & 4.111 & 17.78 & $+59\%$\\
\end{tabular}
\end{ruledtabular}
\caption{Maximum-mass configurations of the three models of Sec.~\ref{sec:numtest}. The first four numerical columns are obtained with the flat-space EoS: maximum mass $M_{\max}$, its radius $R$, central energy density $\varepsilon_c$ and compactness $2GM_{\max}/R$. The column $|\delta M|/M$ is the relative difference of the mass obtained with the Painlev\'e--Gullstrand integrals~\eqref{eq:PGints} for the same central chemical potential. The last three columns give the maximum mass, its radius and the relative change of the maximum mass when pressure and energy density are rescaled by $\ee^{\nu/2}$, Eq.~\eqref{eq:HM}. Masses are in units of $\Msun$, radii in km and $\varepsilon_c$ in MeV\,fm$^{-3}$.}
\label{tab:Mmax}
\end{table}

The results are shown in Fig.~\ref{fig:MR} and Table~\ref{tab:Mmax}. The mass--radius curves obtained from Eq.~\eqref{eq:PGints} fall on top of those of the flat-space EoS. For stars of equal central chemical potential the masses and radii agree to better than $10^{-8}$ for the neutron gas and to better than $10^{-11}$ for the other two models along the whole sequences, which is the accuracy of the quadrature and of the radial integration, and not a physical difference. Notice that the agreement is not a consequence of weak gravity. The maximum-mass Walecka star has a compactness $2GM/R=0.62$, and the metric functions inside it are far from their Minkowski values, as we show next.

\subsection{Metric Functions Across a Massive Star}\label{sec:profile}

\begin{figure}[t]
\includegraphics[width=\textwidth]{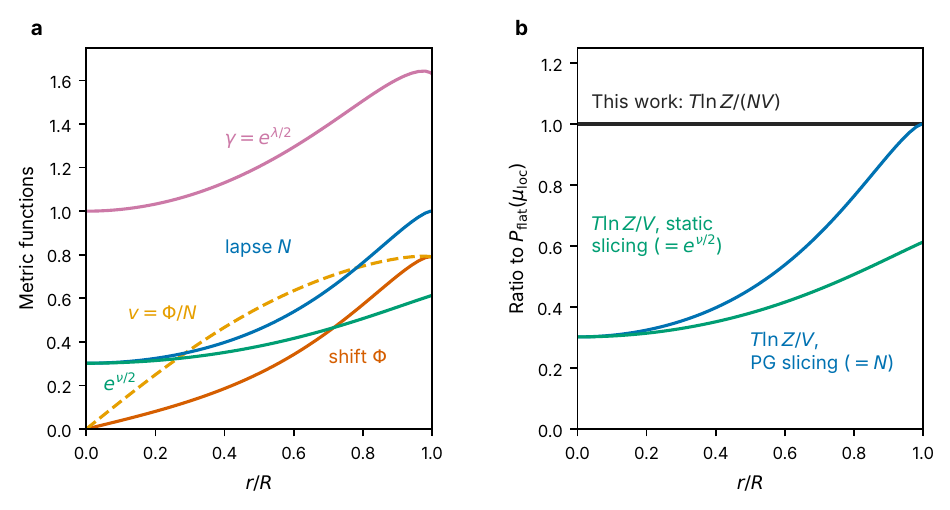}
\caption{Interior of the maximum-mass star of the $\sigma\omega\rho$ Walecka model ($M=2.578\,\Msun$, $R=12.21$~km). (a) Redshift factor $\ee^{\nu/2}$, lapse $N$, shift $\Phi$, velocity $v=\Phi/N$ of the fluid relative to the freely falling frame and boost factor $\gamma=\ee^{\lambda/2}$, Eqs.~\eqref{eq:PG} and \eqref{eq:Nv}, as functions of the radial coordinate $r$. (b) Ratios to the flat-space pressure evaluated at the local chemical potentials, $P_\flt(\mu_\loc)$. The pressure obtained from the Painlev\'e--Gullstrand integrals, $T\ln Z/(NV)$ in Eq.~\eqref{eq:PGints}, equals $P_\flt(\mu_\loc)$ within $10^{-12}$ at every radius. The quantity $T\ln Z/V$ differs from it by the lapse of the slicing, $N$ in PG slicing and $\ee^{\nu/2}$ in static slicing.}
\label{fig:profile}
\end{figure}

Figure~\ref{fig:profile}(a) shows the metric functions inside the maximum-mass star of the Walecka model. The redshift factor $\ee^{\nu/2}$ rises from $0.30$ at the center to $0.61$ at the surface. The lapse coincides with it at the center, where the shift vanishes, and reaches $N=1$ at the surface. The shift grows monotonically to $\Phi(R)=\sqrt{2GM/R}=0.79$. The fluid moves relative to the freely falling frame with a velocity that reaches $v\simeq0.79$ in the outer layers, where $\gamma\simeq1.6$, so the Fermi surface in that frame is a strongly deformed ellipsoid. The neutron chemical potential measured by static observers drops from $\mu_{n,\loc}=1912$~MeV at the center, where $n_B=0.77$~fm$^{-3}$, to $940.5$~MeV at the surface, while the product $\ee^{\nu/2}\mu_{n,\loc}=577$~MeV is the same at every radius, as required by Eq.~\eqref{eq:klein}.

Figure~\ref{fig:profile}(b) compares three quantities with the flat-space pressure at the local chemical potentials. The pressure extracted from the freely falling frame, $T\ln Z/(NV)$, equals $P_\flt(\mu_\loc)$ at every radius within $10^{-12}$, although $N$, $\Phi$ and $\gamma$ change by factors of order one across the star. The same holds for the energy density and the baryon density. The quantity $T\ln Z/V$ is, in contrast, smaller than the pressure by the lapse of the slicing in which it is computed. In PG slicing the factor is $N$, and in static slicing, where the volume is the proper volume, it is $\ee^{\nu/2}$. Both factors are as small as $0.30$ at the center of this star. The second case is the one relevant for the comparison with the literature.

\subsection{Origin of the Metric-dependent EoS in the Literature}\label{sec:HM}

We can now locate the step at which the calculation of Refs.~\cite{HM1,HM2} departs from the present one. Those works evaluate the partition function of the Dirac field in a box around the radius $r$, small enough for $\nu$ to be treated as a constant, in which the metric is, in our notation, $\dd s^2=\ee^{\nu}\dd\bar t^{\,2}-\dd X^2-\dd Y^2-\dd Z^2$ with proper Cartesian coordinates $X,Y,Z$, and they use a diagonal tetrad. This is the static slicing of Sec.~\ref{sec:thermal}, with lapse $\ee^{\nu/2}$, vanishing shift and proper volume $V$. The single-particle energies conjugate to $\bar t$ are $\ee^{\nu/2}\omega_k$, with $\mathbf k$ the momentum measured by the static observer, and the resulting partition function is $\ln Z=\beta\,\ee^{\nu/2}V\,P_\flt(T_\loc,\mu_\loc)$. This is Eq.~\eqref{eq:main} in static slicing, and we agree with it. The difference arises in the next step, where pressure and energy density are obtained from $\ln Z$ with the flat-space formulas, $P=T\ln Z/V$ and the corresponding expression for $\varepsilon$. At $T=0$ this gives
\begin{equation}
P_{\rm resc}=\ee^{\nu/2}P_\flt(\mu_\loc),\qquad \varepsilon_{\rm resc}=\ee^{\nu/2}\varepsilon_\flt(\mu_\loc),
\label{eq:HM}
\end{equation}
with the number density still given by the flat expression at $\mu_\loc$. In Ref.~\cite{HM1} this appears as an overall factor $\ee^{\nu/2}$ multiplying the flat-space pressure and energy density of the neutron gas written in terms of the number density, and in Ref.~\cite{HM2} the same factor multiplies the corresponding expressions of the $\sigma\omega$ model.

The factor $\ee^{\nu/2}$ in Eq.~\eqref{eq:HM} is the lapse. The Hamiltonian in Eq.~\eqref{eq:Zdef} generates translations in the Killing time $\bar t$, whereas the static observers who measure pressure and energy density use their proper time $\tau$, with $\dd\tau=\ee^{\nu/2}\dd\bar t$. The quantity $-T\ln Z/V$ is therefore the density of Killing energy (more precisely, of the grand potential conjugate to $\bar t$) per unit proper volume, which is $\ee^{\nu/2}$ times the local grand-potential density $-P_\loc$. This is the statement made below Eq.~\eqref{eq:main} that $T\ln Z/V=NP_\loc$ is not the pressure, specialized to $N=\ee^{\nu/2}$. The pressure and the energy density that enter the stress tensor, and hence the TOV equations, are the eigenvalues of $T^{\mu\nu}$ in the orthonormal frame of the static observer, i.e.\ $P_\flt(\mu_\loc)$ and $\varepsilon_\flt(\mu_\loc)$, without the factor.

Using Eq.~\eqref{eq:HM} in the TOV equations has two consequences. First, the hydrostatic equation $\dd P/\dd r=-\tfrac12(\varepsilon+P)\nu'$, combined with $\dd P_\flt=n\,\dd\mu_\loc$ and $\varepsilon_\flt+P_\flt=\mu_\loc n$, becomes
\begin{equation}
\frac{\dd\mu_\loc}{\dd r}=-\Big(\mu_\loc+\frac{P_\flt}{n}\Big)\frac{\nu'}{2},
\label{eq:HMklein}
\end{equation}
instead of Eq.~\eqref{eq:klein}. The product $\ee^{\nu/2}\mu_\loc$ is then no longer constant across the star, in conflict with the constant $\mu$ that defines the partition function~\eqref{eq:Zdef} from which Eq.~\eqref{eq:HM} was obtained. This is the inconsistency anticipated in the consistency check below Eq.~\eqref{eq:klein}. Second, since $\ee^{\nu/2}<1$ everywhere, both the pressure and the energy density that source the gravitational field are reduced, the more so the deeper the potential, and the stars can carry more mass.

In order to quantify the second point, we solved the structure equations with Eq.~\eqref{eq:HM}, i.e.\ $\dd m/\dd r=4\pi r^2\varepsilon_{\rm resc}$, $\nu'=2(m+4\pi r^3P_{\rm resc})/[r(r-2m)]$ and Eq.~\eqref{eq:HMklein}, where $n=(\varepsilon_\flt+P_\flt)/\mu_\loc$ is the density conjugate to $\mu_\loc$. Because $\ee^{\nu/2}$ now appears explicitly, its central value has to be found by shooting until $\nu(R)=\ln(1-2M/R)$ to agree with Birkhoff's theorem. The results are the dashed lines of Fig.~\ref{fig:MR}(a) and the last columns of Table~\ref{tab:Mmax}. For the neutron gas the maximum mass rises from $0.710\,\Msun$ to $0.833\,\Msun$, an increase of $17\%$, which reproduces the values $0.71\,\Msun$ and $0.83\,\Msun$ reported in Ref.~\cite{HM1}. With the same prescription the maximum mass of the bag model increases by $37\%$, from $2.01\,\Msun$ to $2.74\,\Msun$, and that of our Walecka parameter set by $59\%$, from $2.58\,\Msun$ to $4.11\,\Msun$. Ref.~\cite{HM2} reports an increase from $1.61\,\Msun$ to $2.24\,\Msun$ for a $\sigma\omega$ model with a different parameter set, which we have not tried to reproduce. These shifts are therefore not gravitational corrections to the EoS. They measure the size of the lapse, which is between $0.2$ and $0.6$ at the centers of these configurations, and they disappear once $T\ln Z/V$ is divided by it.

\subsection{Structural Stability and What a Modified EoS Would Have Implied?} 

With the flat EoS in local variables, the stability analysis is the standard one as well. The static criterion states that along a sequence of equilibria a configuration can be stable only where $\dd M/\dd\varepsilon_c>0$, with $\varepsilon_c$ the central energy density, the fundamental mode changing sign at the maximum of $M(\varepsilon_c)$~\cite{HTWW,Glendenning}. The dynamical criterion follows from Chandrasekhar's equations for radial perturbations~\cite{Chandra64}, conveniently written as the two first-order equations of Gondek et al.~\cite{Gondek} for the relative displacement $\xi=\Delta r/r$ and the Lagrangian pressure perturbation $\Delta P$. As expected, the squared frequency $\omega_0^2$ of the fundamental mode changes sign exactly at the maximum mass.

A hypothetical explicit dependence of the EoS on the metric would not simply shift the mass--radius curve. As shown above, Eqs.~\eqref{eq:TOV} would no longer follow from $\nabla_\mu T^{\mu\nu}=0$. The hydrostatic equation would acquire a term $(\partial_\Phi P)\Phi'$ and $\varepsilon$ would have to be computed from $\langle T^{00}\rangle$ rather than from the Euler relation. The perturbation $\Delta P$ in the radial-oscillation equations of Ref.~\cite{Gondek} would contain $(\partial_\Phi P)\Delta\Phi$, with $\Delta\Phi$ the Lagrangian perturbation of the shift induced by the perturbations of $m(r)$ and $\nu(r)$, so the pulsation equations would have to be rederived as well.

\section{Summary}
We have derived the Dirac equation on a static star in Painlev\'e--Gullstrand coordinates, keeping both lapse and shift, and found the Hermitian shift term $-\tfrac12\{\Phi,p_r\}$. In the local-density approximation the grand potential is $\ln Z=\beta NVP_\flt(T_\loc,\mu_\loc)$ exactly, for any mass, temperature and chemical potential. The shift turns out to be a Lorentz boost between the freely falling tetrad and the static fluid. It deforms the Fermi sphere into an off-center ellipsoid and rescales volumes and densities by $\gamma$, but it leaves the EoS in local variables untouched. The result does not depend on the slicing or on the tetrad, because $Z$ only depends on the Killing generator. First-order gradient corrections vanish by symmetry, and the second-order ones, $(\lambda_{\rm dB}/L)^2\simeq2\times10^{-39}$ for neutron matter at twice saturation density, are of the same order as the curvature corrections of the Riemann-normal-coordinate expansion, which we extended to massive fermions and to second order in the Ricci scalar. That expansion cannot see the $O(1)$ metric factors and should be read as complementary to the present calculation. Replacing $\mathbf p\!\cdot\!\hat r$ by $|\mathbf p|$, or setting the lapse to one inside matter, is what produces spurious effects linear in the shift.

For degenerate neutron matter, $npe$ matter in $\beta$ equilibrium, polytropes, the MIT bag model and the $\sigma\omega\rho$ Walecka model, the mass--radius relations, the maximum masses and the radial-stability limits are therefore those of the flat EoS, for any fermion mass. Massless gases are special only in that $P=\varepsilon/3$ survives any rescaling. We verified this numerically by building stars directly from the Painlev\'e--Gullstrand momentum integrals with the lapse and shift of each configuration. Masses and radii agree with those of the flat EoS to better than $10^{-8}$, even for a star of compactness $0.62$ in which the lapse drops to $0.30$ at the center. We also traced the modifications reported in Refs.~\cite{HM1,HM2} to the use of $T\ln Z/V$ as the pressure, which leaves a factor $\ee^{\nu/2}$, the lapse of the static slicing, in both pressure and energy density. With that factor we reproduce the increase of the maximum mass of the neutron gas from $0.71\,\Msun$ to $0.83\,\Msun$ quoted there. Our derivation thus puts the HTWW argument, the estimates of Glendenning and Weber and the general proof of Li \emph{et al.}\ on an explicit microscopic footing, and it identifies the pitfalls through which spurious gravitational modifications of the EoS arise. 

Natural extensions are the explicit evaluation of the $O(\epsilon_g^2)$ gradient terms, a fermionic treatment of the complete $O(\Rc^2)$ curvature corrections, and the dynamical, out-of-equilibrium environments of neutron-star mergers, where no Killing time exists and the present argument does not apply. Nevertheless, the separation of scales suggests that the first two extensions remain of relative order $\epsilon_g^2$, and that in neutron-star mergers gravity leaves the local EoS unchanged as long as the metric varies slowly, in space and in time, on microscopic scales.

\begin{acknowledgments}
J.C.J. acknowledges support from the Conselho Nacional de Desenvolvimento Científico e Tecnológico (CNPq) under Grant Nos.~151390/2024-0, 201218/2025-9, and 201307/2026-0. L. F. B. was supported by Coordenação de Aperfeiçoamento de Pessoal de Nível Superior (CAPES) and the Conselho Nacional de Desenvolvimento Científico e Tecnológico (CNPq).
\end{acknowledgments}

\appendix

\section{Curvature Corrections in Riemann Normal Coordinates}\label{app:curv}

In RNC around a point $x_0$, the Bunch--Parker momentum-space representation of the Feynman propagator of a scalar field with action $\tfrac12(\partial\phi)^2-\tfrac12(m^2+\xi\Rc)\phi^2$ is~\cite{BunchParker}
\begin{equation}
G(k)=\frac{1}{k^2+m^2}-\Big(\xi-\frac16\Big)\frac{\Rc}{(k^2+m^2)^2}+G_4(k)+\dots,
\label{eq:BP}
\end{equation}
with Euclidean $k$, where $G_4=O(\Rc^2,R_{\mu\nu}R^{\mu\nu},R_{\mu\nu\rho\sigma}R^{\mu\nu\rho\sigma},\Box\Rc,\Rc_{;\mu\nu}k^\mu k^\nu/k^2,\dots)$ collects the complete second-order terms. The $-\tfrac16\Rc$ comes from expanding $\sqrt{g}\,g^{\mu\nu}$ in RNC, and $(\xi-\tfrac16)\Rc$ is the first Seeley--DeWitt coefficient~\cite{DeWitt,Vassilevich}. For a Dirac field $(\ii\gamma^\mu\nabla_\mu)^2=-\Box+\Rc/4$ (Lichnerowicz~\cite{Lichnerowicz}), so the squared operator is that of a scalar with $\xi_F=1/4$ and $\det(\ii\slashed\nabla-m)=\det(-\Box+m^2+\Rc/4)^{2}$ (four spinor components, square root of $DD^\dagger$)~\cite{ParkerToms,Mandal2025}. Thermal field theory is set up as usual, with imaginary time of period $\beta$, fermionic Matsubara frequencies and $k_0=\omega_n+\ii\mu$. The pressure is $P=T\ln Z/V$ with
\begin{equation}
\ln Z=2\,\mathrm{Tr}\ln\big[G_0^{-1}+\delta\big]+(\text{terms from }G_4),\quad \delta\equiv\Big(\xi-\frac16\Big)\Rc,
\label{eq:lnZcurv}
\end{equation}
because to the order of Eq.~\eqref{eq:BP} the propagator is $G=(G_0^{-1}+\delta)^{-1}+O(\Rc^2)$ with $G_0^{-1}=k^2+m^2$.

Expanding $\mathrm{Tr}\ln(G_0^{-1}+\delta)=\mathrm{Tr}\ln G_0^{-1}+\delta\,\mathrm{Tr}G_0-\tfrac12\delta^2\,\mathrm{Tr}G_0^2+\dots$ and noting that $\partial_{m^2}\ln(k^2+m^2)=G_0$ and $\partial^2_{m^2}\ln(k^2+m^2)=-G_0^2$, one finds, with $P_0$ the flat pressure as a function of $m^2$ at fixed $T$ and $\mu$,
\begin{equation}
P=P_0+\delta\,\frac{\partial P_0}{\partial m^2}+\frac{\delta^2}{2}\frac{\partial^2P_0}{\partial(m^2)^2}+P^{(G_4)}+O(\Rc^3),
\label{eq:identity}
\end{equation}
which is Eq.~\eqref{eq:massshift}. All the $\Rc$ dependence of mass-shift type is thus fixed by the flat pressure. Only $P^{(G_4)}$ needs new integrals, and it is not of the form $\Rc^2\times f(\mu,T)$ alone. The identity holds for any $m$, $T$, $\mu$, and for bosons with $\ln Z=-\tfrac12\mathrm{Tr}\ln$ and the same $\delta$.

For a massless scalar at $\mu=0$, $P_0=\pi^2T^4/90-m^2T^2/24+O(m^3)$~\cite{KapustaGale}, so $\partial_{m^2}P_0|_{m=0}=-T^2/24$ and $P_1=-(\xi-\tfrac16)\Rc T^2/24$. At $\xi=0$ this is $+\Rc T^2/144$, the result of Ref.~\cite{Mandal2025}. For Dirac fermions with two spin states, $\partial_{m^2}P_0=2T\sum_n\int\frac{\dd^3p}{(2\pi)^3}G_0=\int\frac{\dd^3p}{(2\pi)^3}\frac{1}{\omega_p}[1-f_+-f_-]$, where $f_\pm=[\ee^{(\omega_p\mp\mu)/T}+1]^{-1}$ are the particle and antiparticle occupation numbers. Dropping the vacuum term and setting $m=0$, $\int_0^\infty p\,[f_++f_-]\dd p=\mu^2/2+\pi^2T^2/6$, so that
\begin{equation}
P_1=-\Big(\xi-\frac16\Big)\Rc\Big[\frac{\mu^2}{4\pi^2}+\frac{T^2}{12}\Big]\xrightarrow{\ \xi=1/4\ }-\frac{\Rc\mu^2}{48\pi^2}-\frac{\Rc T^2}{144}.
\label{eq:P1m0}
\end{equation}
At $T=0$ and $m\ne0$, $\partial_{m^2}P_0=-\frac{1}{4\pi^2}[k_F\omega_F-m^2\ln\frac{k_F+\omega_F}{m}]=-n_s/(2m)$, with $n_s$ the scalar density, which gives the first-order term of Eq.~\eqref{eq:P1massive}.

At $T=0$, differentiating once more at fixed $\mu$, so that $k_F=\sqrt{\mu^2-m^2}$ depends on $m^2$,
\begin{equation}
\frac{\partial^2P_0}{\partial(m^2)^2}=\frac{1}{4\pi^2}\ln\frac{k_F+\omega_F}{m},\qquad
P_2^{(\Rc^2)}=\frac{\delta^2}{8\pi^2}\ln\frac{k_F+\omega_F}{m},
\label{eq:P2}
\end{equation}
which is the second-order term of Eq.~\eqref{eq:P1massive} at $\xi_F=1/4$. As $m\to0$ this term diverges like $\ln(2k_F/m)$. A strictly massless calculation regulates it with an infrared cutoff $\epsilon$ on $p$ and finds $(\xi-\tfrac16)^2\frac{\Rc^2}{8\pi^2}[1+\ln(k_F/\epsilon)]$ up to normalization. The two forms are not limits of each other because the true expansion parameter is $\Rc/(k^2+m^2)$, unbounded for massless modes with $k\lesssim\sqrt\Rc$. The divergence is harmless in practice (the phase space of those modes is $\sim\Rc^{3/2}$), but it shows that the $\Rc^2$ term of the massless degenerate gas is not reliably given by the derivative expansion. Together with the missing $G_4$ invariants, this is why we regard the second-order result as incomplete.

For NS matter $\Rc=8\pi G(\varepsilon-3P)$. With $\varepsilon\simeq300$~MeV\,fm$^{-3}$, $P\ll\varepsilon$ and $G=6.71\times10^{-45}$~MeV$^{-2}$, $\Rc\simeq3.9\times10^{-34}$~MeV$^2=1.0\times10^{-38}$~fm$^{-2}$, i.e.\ a curvature radius $\Rc^{-1/2}\simeq10$~km. For $\mu\simeq1$~GeV the first-order correction is $|P_1/P_0|=\Rc/(4\mu^2)\simeq10^{-40}$ and the second-order one $\sim10^{-80}$. For comparison, the gradient parameter of Sec.~\ref{sec:thermal} is $\epsilon_g^2=(\lambda_{\rm dB}/L)^2=(0.47\ {\rm fm}/10^{19}\ {\rm fm})^2=2.2\times10^{-39}$, which coincides with $\Rc/p_F^2=2.2\times10^{-39}$ for $p_F=420$~MeV. The curvature corrections are the second-order gradient corrections, as they must be, since $\Rc$ is built from second derivatives of the metric.

\section{Cartan derivation for the PG tetrad}\label{app:cartan}
With $\dd t=e^0/N$ and $\dd r=e^1-(\Phi/N)e^0$,
\begin{align}
\dd e^0&=\frac{N'}{N}e^1\wedge e^0, &
\dd e^1&=\frac{\Phi'}{N}e^1\wedge e^0,\nonumber\\
\dd e^2&=\frac1r\Big(e^1-\frac\Phi Ne^0\Big)\wedge e^2, &
\dd e^3&=\frac1r\Big(e^1-\frac\Phi Ne^0\Big)\wedge e^3+\frac{\cot\theta}{r}e^2\wedge e^3 .
\label{eq:de}
\end{align}
Solving $\dd e^a=-\omega^a{}_b\wedge e^b$ with $\omega_{ab}=-\omega_{ba}$~\cite{MTW,Nakahara} gives Eq.~\eqref{eq:omega}. For instance, $-\omega^2{}_0\wedge e^0=-\frac{\Phi}{Nr}e^0\wedge e^2$ reproduces the $e^0\wedge e^2$ term of $\dd e^2$, and $-\omega^0{}_1\wedge e^1=\frac{N'}{N}e^1\wedge e^0$ reproduces $\dd e^0$. The vector part of the spinor connection is $\bar\gamma^\mu\Gamma_\mu=\tfrac12(\nabla_\mu e_a{}^\mu)\gamma^a$ with $\nabla_\mu e_a{}^\mu=\frac{1}{\sqrt{-g}}\partial_\mu(\sqrt{-g}\,e_a{}^\mu)$. For $e_0{}^r=-\Phi/N$, $e_1{}^r=1$, $e_2{}^\theta=1/r$ and $\sqrt{-g}=Nr^2\sin\theta$ this gives $-\frac1N(\Phi'+2\Phi/r)$, $\frac{N'}{N}+\frac2r$ and $\frac{\cot\theta}{r}$, respectively, which is Eq.~\eqref{eq:gG}. As an independent check, the same result follows from the frame components $\omega_{01}(e_0)=N'/N$, $\omega_{01}(e_1)=-\Phi'/N$, $\omega_{02}(e_2)=\omega_{03}(e_3)=-\Phi/(Nr)$, $\omega_{12}(e_2)=\omega_{13}(e_3)=1/r$, $\omega_{23}(e_3)=\cot\theta/r$ and the products $\gamma^a\gamma^a\gamma^b=\eta^{aa}\gamma^b$, $\gamma^b\gamma^a\gamma^b=-\eta^{bb}\gamma^a$ (no sum).

\section{Dirac Equation in Schwarzschild Coordinates}\label{app:schw}
For the metric~\eqref{eq:schw} take the orthonormal frame $e_0=\ee^{-\nu/2}\partial_{\bar t}$, $e_1=\ee^{-\lambda/2}\partial_r$, $e_2=\frac1r\partial_\theta$, $e_3=\frac{1}{r\sin\theta}\partial_\varphi$, with dual one-forms $e^0=\ee^{\nu/2}\dd\bar t$, etc. The non-zero spin-connection components $\omega_{ab\mu}=e^\nu{}_a\nabla_\mu e_{b\nu}$ are $\omega_{01\bar t}=\tfrac12\nu'\ee^{(\nu-\lambda)/2}$, $\omega_{21\theta}=-\ee^{-\lambda/2}$, $\omega_{31\varphi}=-\sin\theta\,\ee^{-\lambda/2}$, $\omega_{32\varphi}=-\cos\theta$, and the Fock--Ivanenko coefficients $\Gamma_\mu=\frac14\omega_{ab\mu}\gamma^a\gamma^b$~\cite{BrillWheeler} read
\begin{equation}
\Gamma_{\bar t}=\tfrac14\nu'\ee^{(\nu-\lambda)/2}\gamma^0\gamma^1,\quad \Gamma_r=0,\quad \Gamma_\theta=\tfrac12\ee^{-\lambda/2}\gamma^1\gamma^2,\quad
\Gamma_\varphi=\tfrac12\sin\theta\,\ee^{-\lambda/2}\gamma^1\gamma^3+\tfrac12\cos\theta\,\gamma^2\gamma^3 .
\label{eq:FI}
\end{equation}
Using $\gamma^0\gamma^0\gamma^1=\gamma^1$, $\gamma^2\gamma^1\gamma^2=\gamma^3\gamma^1\gamma^3=\gamma^1$ and $\gamma^3\gamma^2\gamma^3=\gamma^2$, the contributions to $\ii\bar\gamma^\mu\Gamma_\mu\psi$ are $\ii\frac{\nu'}{4}\ee^{-\lambda/2}\gamma^1\psi$ from $\mu=\bar t$, $\ii\frac{\ee^{-\lambda/2}}{2r}\gamma^1\psi$ from $\mu=\theta$, and $\ii\frac{\ee^{-\lambda/2}}{2r}\gamma^1\psi+\ii\frac{\cot\theta}{2r}\gamma^2\psi$ from $\mu=\varphi$. Summing,
\begin{equation}
\ii\Big[\ee^{-\nu/2}\gamma^0\partial_{\bar t}+\ee^{-\lambda/2}\gamma^1\Big(\partial_r+\frac{\nu'}{4}+\frac1r\Big)
+\frac{\gamma^2}{r}\Big(\partial_\theta+\frac{\cot\theta}{2}\Big)+\frac{\gamma^3}{r\sin\theta}\partial_\varphi\Big]\psi=m\psi .
\label{eq:schwDE}
\end{equation}
The coefficient of $\gamma^1$ is $\nu'/4$, with a positive sign. The same follows from $\bar\gamma^\mu\Gamma_\mu=\frac12\frac{1}{\sqrt{-g}}\partial_\mu(\sqrt{-g}e_a{}^\mu)\gamma^a$ with $\sqrt{-g}=\ee^{(\nu+\lambda)/2}r^2\sin\theta$.

\end{document}